\documentclass[letterpaper,twocolumn,10pt]{article}
\usepackage{usenix2019_v3}

\usepackage{tikz}
\usepackage{multirow}
\usepackage{amsmath}
\usepackage{subcaption}

\usepackage{enumitem}
\setlist[itemize]{nosep, topsep=2pt, partopsep=0pt, leftmargin=1.3em}
\makeatletter
\renewcommand\section{\@startsection{section}{1}{\z@}{-2.0ex plus -0.5ex minus -0.2ex}{0.65ex plus 0.2ex}{\reset@font\large\bf}}
\renewcommand\subsection{\@startsection{subsection}{2}{\z@}{-1.6ex plus -0.4ex minus -0.2ex}{0.45ex plus 0.2ex}{\reset@font\normalsize\bf}}
\renewcommand\paragraph{\@startsection{paragraph}{4}{\z@}{0.7ex plus 0.2ex minus 0.1ex}{-0.8em}{\reset@font\normalsize\bf}}
\g@addto@macro\normalsize{%
  \setlength\abovedisplayskip{4pt plus 1pt minus 1pt}%
  \setlength\belowdisplayskip{4pt plus 1pt minus 1pt}%
  \setlength\abovedisplayshortskip{2pt plus 1pt}%
  \setlength\belowdisplayshortskip{2pt plus 1pt}%
}
\makeatother

\usepackage{xspace}
\newcommand{\sys}{LegatoServe\xspace}
\usepackage{amssymb}

\begin{document}

\date{}

\title{\Large \bf \sys: Goodput-Optimized Serving for Real-Time Streaming Text-to-Speech}

\author{
{\rm Fei Fang$^{1}$\thanks{This work was done during Fei Fang's internship at Telos.} \quad Yuchu Luo$^{2}$ \quad Yuhan Zhou$^{3}$ \quad Bokai Xu$^{3}$}\\
{\rm Shaolei Zhang$^{4,2}$ \quad Ziyang Ma$^{5,6,2}$ \quad Chen Qian$^{1}$}\\[4pt]
{\small\rm $^{1}$University of California, Santa Cruz \quad $^{2}$Open Interaction Lab \quad $^{3}$Telos}\\
{\small\rm $^{4}$Renmin University of China \quad $^{5}$Shanghai Innovation Institute \quad $^{6}$Shanghai Jiao Tong University}
}

\maketitle

\begin{abstract}
Streaming text-to-speech (TTS) and speech-output omni-modal serving balances time-to-first-audio (TTFA) and playback-continuity service-level objectives (SLOs) against per-GPU goodput.
Unlike text generation, where prefill produces the first token, typical streaming TTS runs several autoregressive (AR) decode steps before the vocoder emits the first audio chunk, whereas subsequent decode steps only need to keep pace with playback.
Prefill--decode disaggregation still places all decode steps on the same GPUs, trading TTFA-bounded step latency against large-batch throughput.
We present \sys, a goodput-optimized streaming TTS serving system coordinating execution, scheduling, and placement. For disaggregated serving, \sys separates first-audio generation from large-batch continuation across dedicated prefill, initial-decode, and continuation-decode pools.
Requests migrate at frame boundaries while buffered audio masks the handoff, allowing continuation GPUs to form large batches without delaying TTFA.
\sys pairs this architecture with profile-driven capacity planning, duration-aware continuation routing, playback-slack scheduling under bursts, and a state-reuse audio detokenizer with sliced first-window preemption and stateless fallback.
On 24 NVIDIA H20 GPUs under a 200\,ms TTFA and stall-free playback SLO, \sys outperforms optimized monolithic and AR/vocoder-split baselines by up to 4.55$\times$ and 2.84$\times$ in goodput across short, medium, and mixed S2-Pro workloads. On mixed traffic, P--I--C gains 24.0\% over stateful-detokenizer monolithic AR and 35.3\% over matched-pool PD. On Qwen3-TTS, where a lightweight vocoder reverses the optimal placement, our planner selects monolithic in-process detokenization on short-to-mixed workloads, avoiding the over-4$\times$ goodput loss of AR/vocoder-split, and activates P--I--C on extended-long passages for a 1.26$\times$ gain over monolithic serving. On Drama~3, a 35B mixture-of-experts model, \sys on eight H20 GPUs sustains 1.39--1.40$\times$ the goodput of optimized monolithic serving and 1.70--1.91$\times$ that of AR/vocoder-split.
\sys is open source at \href{https://github.com/Open-Interaction-Lab/LegatoServe}{\texttt{github.com/Open-Interaction-Lab/LegatoServe}}.
\end{abstract}

\section{Introduction}
\label{sec:intro}
\begin{figure}[t]
    \centering
    \includegraphics[width=\linewidth]{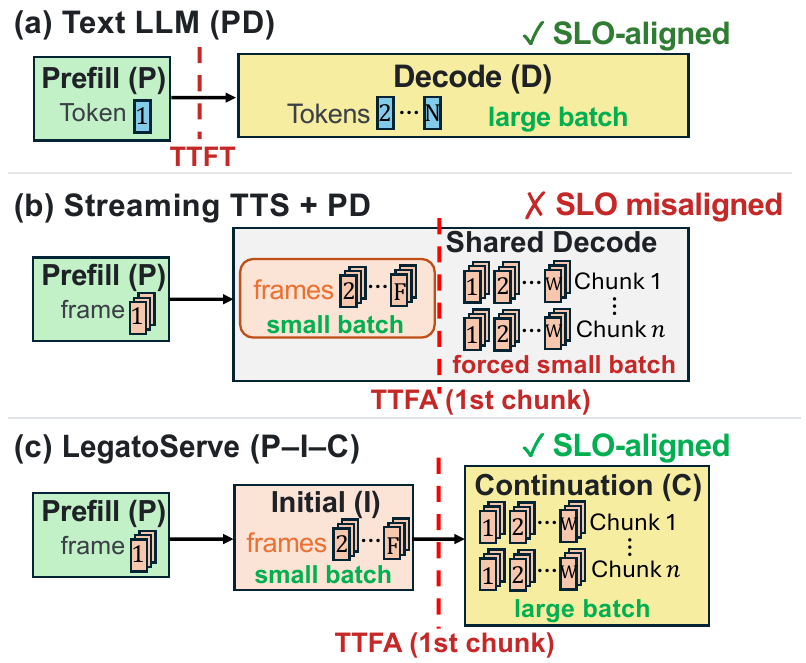}
    \vspace{-4.0ex}
    \caption{SLO-boundary alignment in PD vs.\ \sys.}
    \label{fig:intro}
    \vspace{-1.5ex}
\end{figure}
Interactive voice assistants, live translation, and speech-output omni-modal serving increasingly rely on streaming large language model (LLM) based text-to-speech (TTS) systems~\cite{valle,speartts,audiopalm,liao2026fish,hu2026qwen3,drama3,gong2026moss,defossez2024moshi} that need to start speaking within a few hundred milliseconds and sustain uninterrupted audio under high concurrency.
We measure serving capacity by per-GPU goodput, the highest offered request rate per GPU at which 99\% of requests meet both the time-to-first-audio (TTFA) and playback-continuity service-level objectives (SLOs). Modern LLM serving achieves high goodput by disaggregating prefill from decode (PD)~\cite{zhong2024distserve,patel2024splitwise}, aligning the stage boundary with time-to-first-token (TTFT) (Fig.~\ref{fig:intro}a).
In the multi-frame streaming TTS configurations we study, however, first-audio latency crosses into decode: prefill produces only the first discrete speech frame, so the autoregressive (AR) engine runs several consecutive decode steps to accumulate a first window of frames before the audio detokenizer can synthesize and deliver the first playable audio chunk.
Those early steps sit directly on the TTFA critical path, whereas later continuation steps accumulate playback slack and benefit from large decode batches to amortize model weight reads.
PD disaggregation removes prefill interference, yet leaves all decode steps in one pool (Fig.~\ref{fig:intro}b), creating a sharp tradeoff under tight TTFA SLOs: protecting first-audio latency caps per-step duration and continuation batch size. More broadly, this first-chunk-in-decode pattern arises whenever streaming autoregressive generation, including omni-modal talkers~\cite{defossez2024moshi} and streaming music~\cite{copet2023simple}, accumulates multiple decode steps before emitting its first playable output.

Existing speech serving systems manage interference on shared GPUs through urgency scheduling, playback pacing, or spatial streaming multiprocessor (SM) partitioning~\cite{kamahori2026voxserve,zhi2026omnicast,zhang2026horizonserve}.
When initial and continuation decode share a GPU, however, running large continuation batches forces new arrivals to wait for the current slow step to finish, whereas keeping batches small to protect TTFA limits continuation throughput.
Moreover, adding more replicas merely spreads load across GPUs rather than combining continuation requests into larger batches, while spatial SM partitioning degrades large-batch AR decode efficiency (Sec.~\ref{sec:bg:failure}). We present \sys, a goodput-optimized streaming TTS serving system that coordinates execution, scheduling, and resource placement under first-audio and playback constraints. For disaggregated serving, \sys separates first-audio generation from large-batch continuation across dedicated prefill (P), initial-decode (I), and continuation-decode (C) GPU pools (Fig.~\ref{fig:intro}c).
C workers aggregate continuing requests from the I pool into large batches without delaying initial decode on the same GPU.
Requests cross pools at completed frame boundaries.
As soon as an I worker finishes the first audio window, it dispatches those frames to the detokenizer. It transfers the request's key--value (KV) cache to C asynchronously, so the I-to-C transfer stays off the TTFA critical path.

Running a dedicated continuation pool brings two scheduling problems.
Because utterance lengths range from a few seconds to over a minute, balancing C workers by request count leaves some GPUs overloaded with long requests while others finish early.
\sys instead routes each migrating request using its predicted output duration.
On each C worker, bursts can also push concurrency past the step-time limit, so \sys runs requests with the least playback slack first, capping active batch size without evicting KV caches. When continuation batches grow large, \sys can also split execution into two offset microbatches to shorten admission wait for newly migrated requests (Secs.~\ref{sec:design:continuation}--\ref{sec:design:continuation-sched}).

Audio detokenization is equally critical to streaming goodput and requires both dedicated execution optimizations and model-aware placement.
\sys treats detokenization as a distinct stage $D$ with stateful cross-chunk reuse to avoid redundant computation, sliced first-window preemption to protect TTFA, and stateless fallback to reroute requests without state lock-in.
How $D$ is placed matters just as much, and surprisingly reverses across models: offloading S2-Pro's heavy vocoder onto dedicated GPUs raises goodput by up to 2.24$\times$, whereas doing the same for Qwen3-TTS's lightweight vocoder cuts goodput by over 4$\times$ relative to monolithic serving.
Disaggregation pays off only when continuation residency and step-latency pressure outweigh whole-GPU pool fragmentation, so \sys uses a profile-driven planner to decide when to disaggregate, size pools, and place detokenization for each model, workload, and hardware configuration (Secs.~\ref{sec:design:detokenizer}--\ref{sec:pic:topology}).

We implement \sys on SGLang-Omni~\cite{sglangomni2026} and evaluate it on up to 24 NVIDIA H20 GPUs across S2-Pro, Qwen3-TTS, and Drama~3, reporting the highest passing offered rate where 99\% of requests meet a 200\,ms TTFA and under-10\,ms unbuffered playback-stall SLO (Sec.~\ref{sec:eval:setup}).
On S2-Pro across short, medium, and mixed workloads, \sys achieves 3.47--4.55$\times$ the per-GPU goodput of optimized monolithic serving, 1.55--2.84$\times$ that of AR/vocoder-split, and 3.33--7.70$\times$ that of our S2-Pro port of VoxServe. On mixed traffic, P--I--C gains 24.0\% over monolithic AR and 35.3\% over PD disaggregation under a stateful detokenizer pool. On Qwen3-TTS, confirming this criterion, our planner selects monolithic in-process detokenization on short-to-mixed workloads, avoiding the 4.23--4.34$\times$ penalty of AR/vocoder-split while exceeding VoxServe by 7.1--8.0$\times$, and activates P--I--C on extended-long passages for 1.26$\times$ monolithic goodput. On Drama~3, a 35B mixture-of-experts model~\cite{drama3}, P--I--C on eight GPUs achieves 1.39--1.40$\times$ the goodput of optimized monolithic serving and 1.70--1.91$\times$ that of AR/vocoder-split. Our planner predicts S2-Pro goodput within 5.0\% across adjacent C/D splits on 16 GPUs and picks the faster architecture across all four workloads on S2-Pro and Qwen3-TTS.

This paper makes three contributions:
\begin{itemize}
\item We characterize how sharing a decode pool couples TTFA with continuation batching, and show that differing vocoder costs across models require distinct detokenizer placements rather than one fixed topology (Sec.~\ref{sec:bg}).
\item We design \sys, a goodput-optimized streaming TTS serving system combining three-stage (P--I--C) frame-boundary AR handoffs with duration-aware routing, playback-slack scheduling, stateful streaming detokenization, and profile-driven resource planning (Sec.~\ref{sec:design}).
\item We implement \sys on top of SGLang-Omni and evaluate it through end-to-end comparisons, disaggregation ablations, and component studies across three streaming TTS models on NVIDIA H20 clusters (Secs.~\ref{sec:Implementation}--\ref{sec:eval}).
\end{itemize}
\section{Background and Motivation}
\label{sec:bg}

\subsection{Streaming TTS Execution and Metrics}
\label{sec:bg:model}

\begin{figure}[t]
    \centering
    \includegraphics[width=\linewidth]{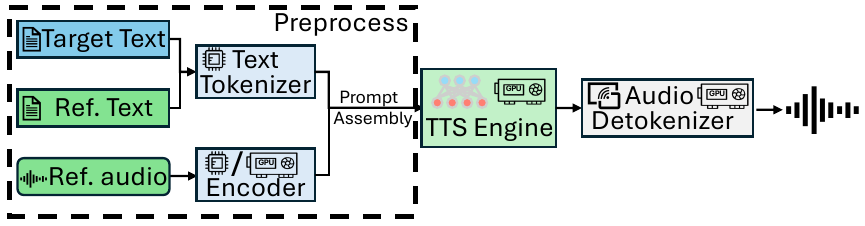}
    \vspace{-4.0ex}
    \caption{End-to-end streaming TTS inference pipeline.}
    \label{fig:pipeline}
    \vspace{-1.5ex}
\end{figure}

\begin{figure*}[t]
    \centering
    \begin{minipage}[t]{0.29\textwidth}
        \centering
        \includegraphics[width=\columnwidth]{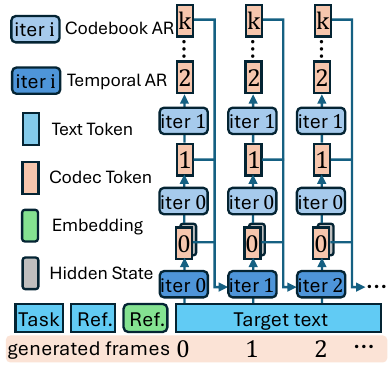}
        \vspace{-4.0ex}
        \caption{Nested AR generation.}
        \label{fig:dualar}
    \end{minipage}
    \hfill
    \begin{minipage}[t]{0.69\textwidth}
        \centering
        \includegraphics[width=\linewidth]{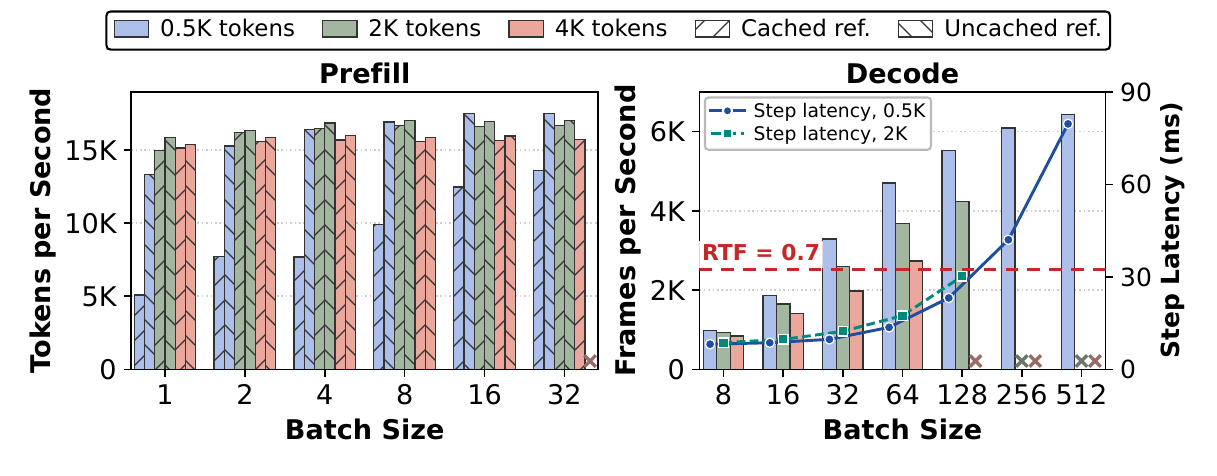}
        \vspace{-4.0ex}
        \caption{S2-Pro AR performance by batch size.}
        \label{fig:batch-vs-tput}
    \end{minipage}
    \vspace{-0.5ex}
\end{figure*}

\noindent\textbf{Streaming TTS pipeline.}
A streaming TTS request passes through preprocessing, an AR engine, and an audio detokenizer (Fig.~\ref{fig:pipeline}).
Preprocessing tokenizes the target text and the reference text of a reference voice clip, pairing them with the clip's discrete audio tokens.
For registered voices, these reference tokens are encoded offline and cached for reuse.
The AR engine runs prefill over the assembled prompt to emit discrete audio \emph{frame}~1 and then decodes subsequent frames autoregressively until end-of-speech, with each frame spanning a fixed duration, for example 46.4\,ms in S2-Pro and Drama~3 or 80\,ms in Qwen3-TTS.
The detokenizer converts frame groups into playable pulse-code modulation (PCM) audio chunks using a vocoder~\cite{hifigan,bigvgan} and streams them to the client.
In streaming deployments, the detokenizer waits for an initial window of $F$ frames before emitting the first chunk, providing enough acoustic context and playback headroom, and streams subsequent chunks as new frames arrive.

\noindent\textbf{Nested autoregressive generation.}
We focus on TTS models with a two-level AR engine, including S2-Pro, MOSS-TTS-Local, Qwen3-TTS, Drama~3, and Moshi~\cite{liao2026fish,gong2026moss,hu2026qwen3,drama3,defossez2024moshi}, which we refer to as nested autoregressive generation following the RQ-Transformer paradigm~\cite{lee2022rqtransformer}.
These models represent each audio frame with multiple discrete codec tokens~\cite{encodec,dac}.
As shown in Fig.~\ref{fig:dualar}, a large Temporal AR backbone takes the assembled prompt and runs one iteration per frame to emit a hidden state $h_t$ and the first codec token $c_0$ of frame~$t$.
Given $h_t$ and $c_0$, a much smaller, shallower Codebook AR sequentially predicts the remaining $k$ codec tokens $c_1, \dots, c_k$ within the same frame, with $k=9$ in S2-Pro and Drama~3, and $k=15$ in Qwen3-TTS.
Although the Codebook AR has far fewer layers and parameters than the Temporal AR, running it $k$ times sequentially per frame still accounts for a substantial share of per-frame latency, weight reads, and kernel-launch overhead.
Across frames, the Temporal AR retains a growing KV cache, whereas the Codebook AR's intra-frame state can be discarded at every completed frame boundary.
Drama~3 is an exception: its codebook decoder also keeps a KV cache across frames.
This terminology unifies names across models, including Slow and Fast AR in S2-Pro, talker and code predictor in Qwen3-TTS, backbone and codebook-MTP decoder in Drama~3, and Temporal and Depth Transformers in Moshi.
Other TTS designs, such as single-loop AR, flow-matching acoustic decoders, or non-autoregressive models, are discussed in Sec.~\ref{sec:discussion}.

\noindent\textbf{Streaming serving metrics and SLOs.}
A streaming TTS service needs to begin playback with low latency and sustain it without stalls.
Let $t_0$ denote the request arrival time at the server and $t_s$ the delivery time of playable audio chunk~$s$.
We measure server-side TTFA as:
\begin{equation}
\mathrm{TTFA} \triangleq t_1 - t_0 .
\label{eq:ttfa-def}
\end{equation}
Following VoxServe~\cite{kamahori2026voxserve}, we measure playback continuity directly by stalls.
Playback starts at $t_1$ with no prebuffering, so chunk~$s$ is due once all earlier chunks of duration $A_j$ finish playing, at $d_s = t_1 + \sum_{j=1}^{s-1} A_j$ with $d_1 = t_1$.
Because each pause shifts later playback forward by the pause duration, cumulative playback stall is the largest delay behind schedule:
\begin{equation}
\mathrm{Stall} \triangleq \max_{s \ge 1}\,(t_s - d_s) .
\label{eq:stall-def}
\end{equation}
Motivated by conversational turn-taking studies and telephony guidelines~\cite{stivers2009universals,itut2003g114}, we require $\mathrm{TTFA} \le 200$\,ms and stall-free playback, defined as $\mathrm{Stall} < 10$\,ms.
We measure serving capacity by per-GPU \emph{goodput}: the highest request arrival rate, divided by the number of GPUs used by the service, at which at least 99\% of requests satisfy both SLOs. In the motivation analysis below (Secs.~\ref{sec:bg:efficiency}--\ref{sec:bg:failure}), where AR stages are profiled in isolation without end-to-end playback, we use two engine-side diagnostics.
First, we set a 150\,ms \emph{engine-TTFA} budget from request arrival to first-chunk codec tokens. With cached reference tokens, preprocessing, first-window detokenization, and delivery take roughly 30--40\,ms in total, so the remaining 50\,ms within the 200\,ms target covers these non-AR steps and their tail variance.
Second, for isolated continuation profiling we measure worst-interval real-time factor (RTF) over audio intervals~$s$ of duration $A_s$ and generation time $G_s$:
\begin{equation}
\mathrm{RTF} \triangleq \max_{s} \frac{G_s}{A_s} .
\label{eq:rtf-def}
\end{equation}
Whole-utterance average RTF can stay below~1 even when late chunks interrupt playback, which is why our end-to-end SLO uses $\mathrm{Stall}$. For isolated profiling, worst-interval RTF catches slow segments, and we bound it at $\rho_{\max}=0.7$ to leave headroom for detokenization and scheduling jitter.

\subsection{Efficiency: Decode Wants Large Batches}
\label{sec:bg:efficiency}

\noindent\textbf{Prefill saturates at small batches.}
Fig.~\ref{fig:batch-vs-tput} shows S2-Pro throughput on one H20 across batch sizes and context lengths, with crosses marking out-of-memory points.
Even with prefix caching enabled for shared prefixes such as system prompts, an uncached reference voice leaves 2K to 4K prompt tokens to prefill and already saturates compute at $b=1$, sustaining about 16K tokens/s with only 4--8\% gains from larger batches.
When the reference voice's KV cache is also resident, prefill shrinks to the 0.5K-token target suffix, starting at 5.1K tokens/s at $b=1$ and reaching 13.6K tokens/s by $b=32$.

\noindent\textbf{Decode scales into large batches.}
Decode throughput climbs over a much wider batch range.
At a 0.5K context, it rises more than $6\times$, from 1.0K frames/s at $b=8$ to 6.1K at $b=256$, and levels off at 6.4K at $b=512$.
Longer contexts add KV-cache reads to every step and exhaust GPU memory sooner, lowering throughput and capping the largest feasible batch at about 237 for 2K tokens and 119 for 4K. The decode plot also shows step latency at 0.5K and 2K contexts against the 32.5\,ms bound for an RTF of 0.7, staying below this limit up to batch~128.

\noindent\textbf{Roofline analysis.}
For BF16 S2-Pro with $k=9$, one decode frame takes about 15.6\,GFLOPs per request and reads roughly 15.5\,GB of weights per batched iteration: 7.3\,GB for the Temporal AR once, 0.8\,GB for the Codebook AR $k$ times, and the output projections.
Counting weight reads alone, decode arithmetic intensity is $AI_{\mathrm{decode}}(b) \approx 15.6\,b / 15.5 \approx 1.0\,b$\,FLOP/byte. The nested loop multiplies compute and weight traffic alike and does not raise this ratio.
On our H20, measured BF16 matrix-multiply and memory-read roofs of 139.7\,TFLOP/s and 3.10\,TB/s give a ridge point near 45\,FLOP/byte.
Small batches such as $b=8$ therefore sit far below the compute roof, and even $b \approx 45$ is only a lower bound once KV-cache and other memory traffic are included.
Uncached prefill, by contrast, reuses weights across many prompt tokens even at $b=1$.
On GPUs with higher compute-to-bandwidth ratios, such as H100, H200, or B200, the ridge point shifts into the hundreds of FLOP/byte, so saturating decode requires even larger batches than on the H20. For the nested-AR models we study, high GPU efficiency therefore requires aggregating decode into large batches, whereas prefill already reaches high utilization at small batches.

\subsection{Latency: Two SLOs Need Separate Decode Pools}
\label{sec:bg:latency}

\noindent\textbf{TTFA governs initial decode.}
A streaming TTS request cannot begin playback until its first chunk of $F$ frames is ready.
Prefill produces the first frame, so the remaining $F-1$ frames require consecutive decode iterations before the detokenizer can produce the first audio chunk.
The latency of these iterations accumulates on the TTFA path, alongside prefill, queueing, and any cross-stage transfer.
Initial decode therefore needs low per-step latency to leave enough time for the rest of the first-audio pipeline.

\noindent\textbf{Playback governs continuation decode.}
After the first chunk, each later chunk only needs to arrive before its playback deadline, so keeping every decode step well below a frame's duration suffices to avoid stalls. For S2-Pro's 46.4\,ms frames, our $\rho_{\max}=0.7$ pacing margin sets this bound at 32.5\,ms. Fig.~\ref{fig:batch-vs-tput}, which also reports decode step latency against this RTF bound, shows that decode stays below 32.5\,ms up to batch~128 across 0.5K--2K contexts, allowing continuation decode to run large, high-throughput batches.

\noindent\textbf{Sharing one decode pool trades off TTFA against batch efficiency.}
In a shared decode batch, one step duration governs both TTFA and continuation throughput.
On S2-Pro with $F=4$, batch~128 takes 23--30\,ms per step across 0.5K--2K contexts (Fig.~\ref{fig:batch-vs-tput}), spending 69--90\,ms of the 150\,ms engine-TTFA budget on three decode steps alone before prefill or queueing.
Initial decode also cannot wait for new arrivals to form large batches, as batch-formation delay directly hurts TTFA despite raising throughput.
Thus, tight TTFA calls for small-batch initial decode, whereas continuation decode wants large batches within its pacing budget.

\subsection{Why Existing Designs Fall Short}
\label{sec:bg:failure}

\begin{figure}[t]
    \centering
    \includegraphics[width=1\linewidth]{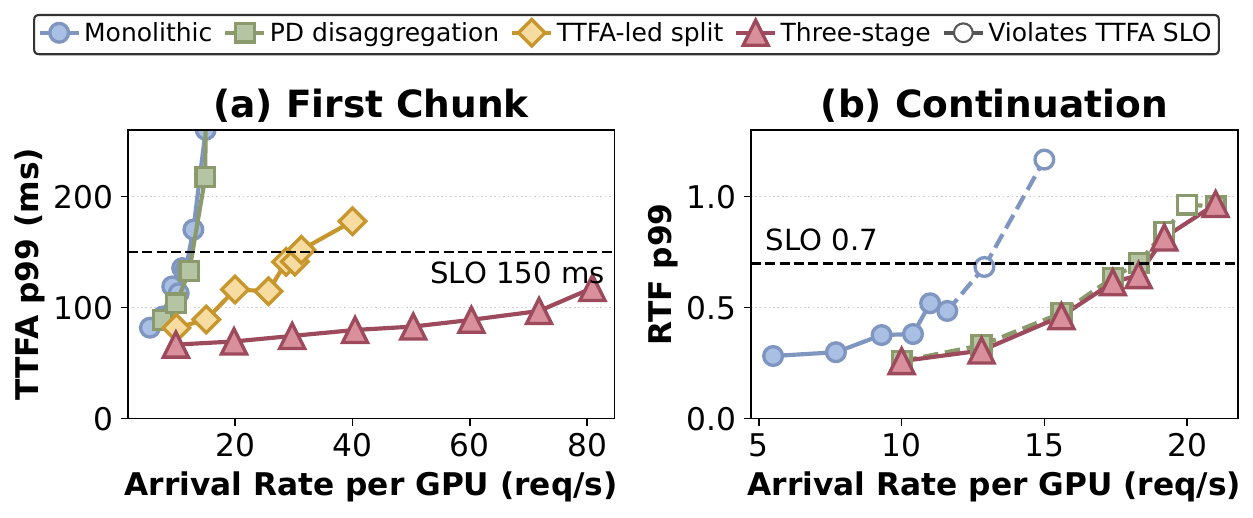}
    \vspace{-3.5ex}
    \caption{Latency across GPU placements.}
    \label{fig:motiv-cuts}\vspace{-1.5ex}
\end{figure}

\begin{figure*}[t]
    \centering
    \includegraphics[width=\textwidth]{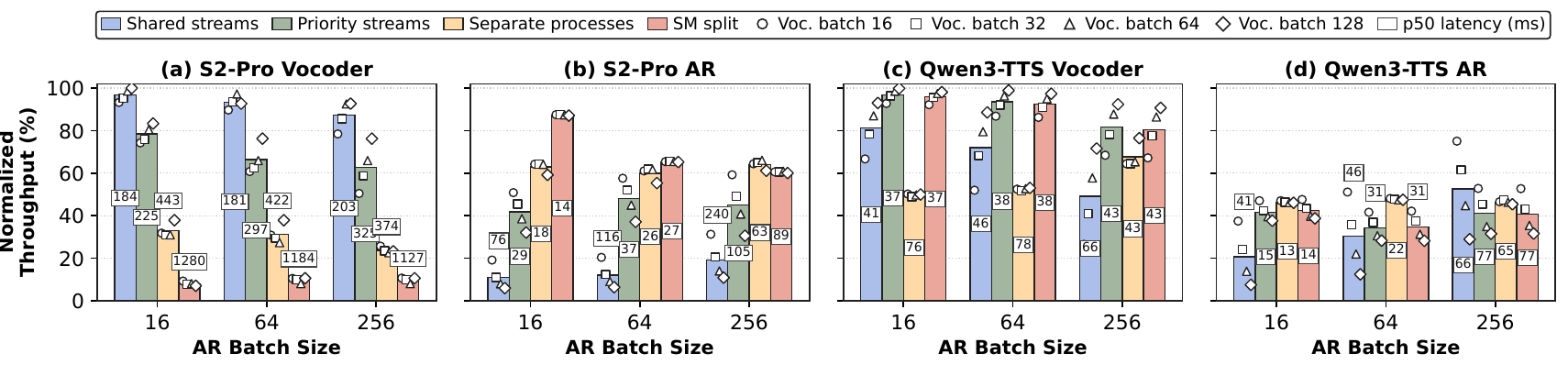}
    \vspace{-3.0ex}
    \caption{AR and vocoder colocation interference on one H20 for S2-Pro and Qwen3-TTS.}
    \label{fig:colocate-interference}\vspace{-1.5ex}
\end{figure*}

\noindent\textbf{Isolating interference across placements.}
Fig.~\ref{fig:motiv-cuts} compares existing monolithic and PD placements on S2-Pro (H20, medium workload) against two first-window-split variants we construct: a two-stage TTFA-led ablation with shared P+I alongside dedicated C, and three-stage P--I--C.
Fig.~\ref{fig:motiv-cuts}a reports p99 engine TTFA normalized by first-chunk GPUs, composed from per-stage profiles plus a 3.3\,ms median KV transfer, while Fig.~\ref{fig:motiv-cuts}b reports p99 worst-segment RTF over 90-frame segments normalized by continuation GPUs, with hollow markers denoting loads that violate the 150\,ms engine-TTFA bound.

Each step isolates one source of interference.
Monolithic serving suffers from both prefill preemption and initial--continuation batch coupling, crossing the 150\,ms TTFA bound near 12 requests/s per GPU while RTF remains below 0.7.
PD disaggregation removes prefill interference so decode sustains roughly 18 requests/s per GPU under the RTF bound, yet still hits the 150\,ms TTFA limit below 15 requests/s because initial and continuation decode share one pool.
TTFA-led placement dedicates continuation GPUs to break this coupling and pushes first-chunk capacity past 30 requests/s, but scheduled prefills still delay initial decode on the shared first-chunk GPU.
Three-stage placement isolates both boundaries, holding composed p99 engine TTFA at 118\,ms even at 80.9 requests/s per first-chunk GPU, excluding continuation and detokenizer GPUs.

\noindent\textbf{Shared-GPU scheduling and colocation.}
Urgency-aware schedulers~\cite{kamahori2026voxserve,zhi2026omnicast} cut queueing for TTFA-critical work, but arriving requests still wait behind an in-flight continuation step.
Chunked prefill~\cite{sarathi} bounds prefill blocking, yet still leaves initial and continuation decode coupled inside one batch.
Spatial SM partitioning~\cite{kamahori2026voxserve,zhang2026horizonserve} avoids waiting by reserving SMs for concurrent work, but reducing SMs severely hurts large-batch AR decode.
On an H20 for S2-Pro and Qwen3-TTS, batch-16 decode retains 82\% and 76\% of full speed on 40 SMs, whereas batch-256 decode drops to 73\% on 72 SMs and 54\% on 40 SMs for both models.

Colocating the audio detokenizer with AR exposes both a sharp model split and sensitivity to the sharing mechanism (Fig.~\ref{fig:colocate-interference}).
For S2-Pro's heavy 21.5\,Hz vocoder, every mechanism contends severely: shared CUDA streams cut AR speed to 11--19\% at 76--240\,ms p50, while SM partitioning drops the vocoder to 8--10\% at 1,127--1,280\,ms p50.
For Qwen3-TTS's lightweight 12.5\,Hz vocoder, colocation remains viable even under 100\% vocoder saturation, yet the mechanism still matters: SM partitioning and priority streams preserve 81--97\% vocoder speed at 37--43\,ms p50 but cap AR at 34--42\%, whereas shared streams retain 52.6\% AR speed at batch 256 while slowing the vocoder to 49--81\%.
Under matched serving load where Qwen3-TTS's vocoder uses only 10--20\% of a GPU, in-process colocation retains 74--77\% of AR speed.
Thus, neither PD disaggregation nor shared-GPU scheduling and SM partitioning resolves the TTFA--batching tradeoff, and audio detokenization needs placement matched to its compute cost. \sys addresses both with a profile-driven planner that chooses between monolithic and three-stage (P, I, and C) AR execution and places detokenization stage $D$ on dedicated GPUs or in-process from profiled stage capacities and colocation throughput (Sec.~\ref{sec:design}).

\vspace{-1.5ex}
\section{System Design of \sys}
\label{sec:design}
\label{sec:pic}

\subsection{Overview}
\label{sec:design:overview}

\sys organizes streaming TTS serving around two decoupled execution paths (Fig.~\ref{fig:overview}).
Each request first traverses a latency-critical path through preprocessing, a prefill worker (P), an initial-decode worker (I), and the detokenizer to emit the first playable chunk within the TTFA budget.
I dispatches the first $F$ frames to the detokenizer and asynchronously hands the request to a continuation worker (C) at frame $H \ge F$. S2-Pro and Qwen3-TTS use $H=F=4$. Drama~3 emits its first window at $F=3$ and stays on I until frame $H=64$.

\noindent\textbf{Preprocessing and routers.}
Preprocessing tokenizes the target and reference text, encodes uncached reference clips when needed, and assembles prompts with reference codec tokens.
The prefill router balances prefix KV-cache locality and load across P workers, while the continuation router routes continuing requests to C workers by predicted duration (Sec.~\ref{sec:design:routing}).

\noindent\textbf{Three-stage AR engine (P, I, C).}
Prefill workers (P) process prompts without interrupting active decode batches, initial-decode workers (I) complete the first chunk's remaining frames for low TTFA, and continuation workers (C) aggregate requests from the I pool into large batches for sustained streaming (Sec.~\ref{sec:pic:stages}).
Each C worker schedules resident requests by playback slack, and supports two-lane microbatching to halve admission wait at high concurrency (Sec.~\ref{sec:design:continuation-sched}).

\noindent\textbf{Audio detokenizer and orchestrator.}
The audio detokenizer converts frames from I and C into playable chunks, reusing vocoder state across chunks on either dedicated GPUs or AR workers (Sec.~\ref{sec:design:detokenizer}).
The orchestrator manages worker lifecycles and tracks cluster load and cache residency, while a profile-driven capacity planner configures pool sizes, detokenizer placement, and per-stage batch limits (Sec.~\ref{sec:pic:topology}).

\subsection{Three-Stage Disaggregation (P--I--C)}
\label{sec:pic:stages}

\noindent\textbf{Frame-boundary state handoff.}
Both P-to-I and I-to-C handoffs occur at a completed audio-frame boundary, after all Codebook AR iterations for that frame finish.
On S2-Pro and Qwen3-TTS, the Codebook AR holds no state needed by later frames, so its intra-frame KV cache is discarded.
The receiving worker resumes directly from the Temporal AR KV cache, the last generated frame, and compact request metadata including sequence position and sampling state, migrating live generation without recomputing the prompt or prior frames.
On Drama~3, the handoff also carries the codebook decoder's KV cache and the recurrent state of the backbone's linear-attention layers.

\begin{figure*}[t]
    \centering
    \includegraphics[width=0.8\linewidth]{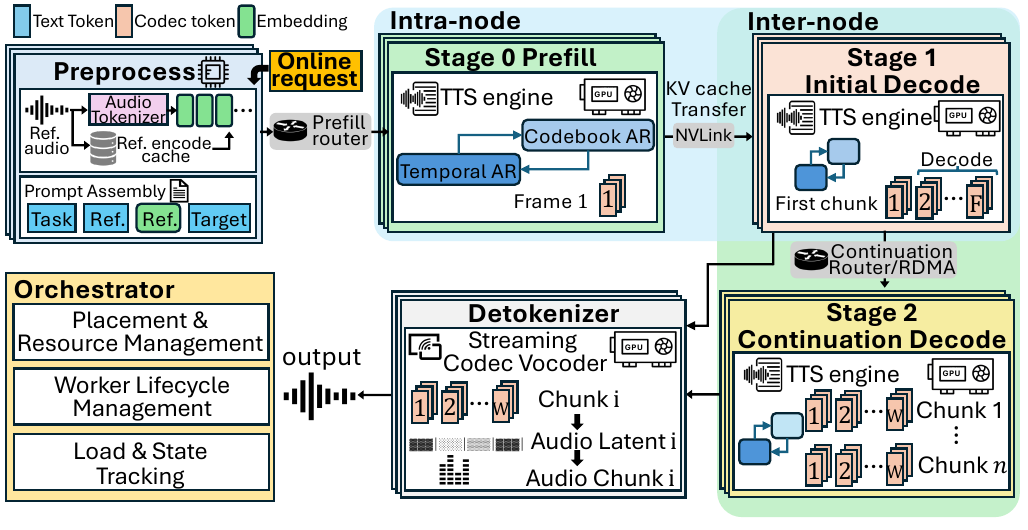}
    \vspace{-2.0ex}
    \caption{\sys design overview.}
    \label{fig:overview}
\end{figure*}

\noindent\textbf{Prefill pool (P).}
\label{sec:pic:prefill}
A prefill worker reuses cached prompt prefixes when available, runs the Temporal AR over the uncached suffix, and runs the Codebook AR to finish frame~1 before sending the KV cache and frame~1 to an I worker.
Because prefill queueing, execution, and the P-to-I transfer all consume the TTFA budget, P caps how long requests wait to form a batch to leave headroom for initial decode and detokenization.

\noindent\textbf{Initial decode pool (I).}
\label{sec:pic:initial}
Requests stay in the I pool for at most $H-1$ steps to generate frames $2, \dots, H$ before finishing or migrating to C, so long utterances never accumulate in I's batch.
Because each request occupies an I worker for at most $H-1$ steps, batches stay small under normal load, while a configured per-worker concurrency cap bounds bursts.
The capacity planner sizes the I pool from offline latency profiles (Sec.~\ref{sec:pic:topology}) so that prefill, P-to-I transfer, queueing, and the first $F-1$ decode steps fit within the TTFA budget.

\noindent\textbf{Continuation decode pool (C).}
\label{sec:pic:continuation}
In steady state, continuation workers keep average step time below a frame's audio duration with headroom for detokenization and step-time variance.
The tightest deadline is the first continuation chunk: before the audio generated on I runs out, the system needs to complete the I-to-C handoff, admit the request on C, decode the next chunk, and detokenize it.
To prevent stalls, \sys starts with smaller early continuation chunks and ramps up to chunk size $W$ for higher detokenizer efficiency once playback slack builds up.

\relax

\subsection{Prefill and Continuation Routing}
\label{sec:design:routing}
\label{sec:design:continuation}

Routing across disaggregated pools balances two goals: dispatching incoming requests to prefill workers for reference prefix-cache locality without creating queueing hotspots, and balancing predicted remaining frame backlogs across continuation workers despite wide variation in utterance lengths.

\noindent\textbf{Prefill router.}
Like prefix-aware LLM serving systems~\cite{sglang,srivatsa2025preble}, the prefill router prefers workers that cache the request's reference prefix while avoiding hotspots on popular voices.
It compares the least-loaded worker caching that prefix against the least-loaded worker overall, and can route outside the affinity set when the former has more than $\delta$ additional requests in flight.
The selected worker fetches the prefix KV cache from an intra-node P peer if available and recomputes it otherwise.
For S2-Pro reference prefixes of 64 to 1,024 tokens, an intra-node NVLink transfer takes under 1\,ms on H20 versus over 10\,ms for recomputation.
We use $\delta=2$ in our experiments to bypass congested workers without immediately replicating prefixes across the pool.

\begin{figure}[t]
    \centering
    \includegraphics[width=0.78\columnwidth]{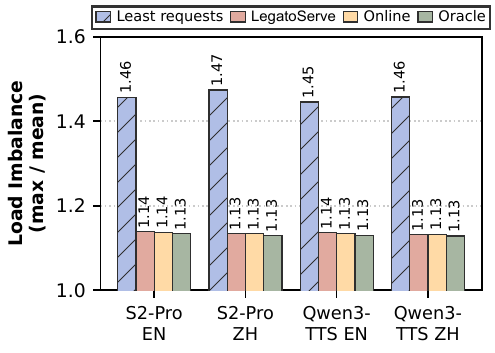}
    \vspace{-1.5ex}
    \caption{Continuation load imbalance across eight workers.}
    \label{fig:route-imbalance}\vspace{-2.8ex}
\end{figure}

\begin{figure*}[t]
    \centering
    \begin{minipage}[t]{0.295\textwidth}
        \centering
        \parbox[c][1.68in][c]{\linewidth}{\centering
            \includegraphics[width=\linewidth,height=1.66in,keepaspectratio]{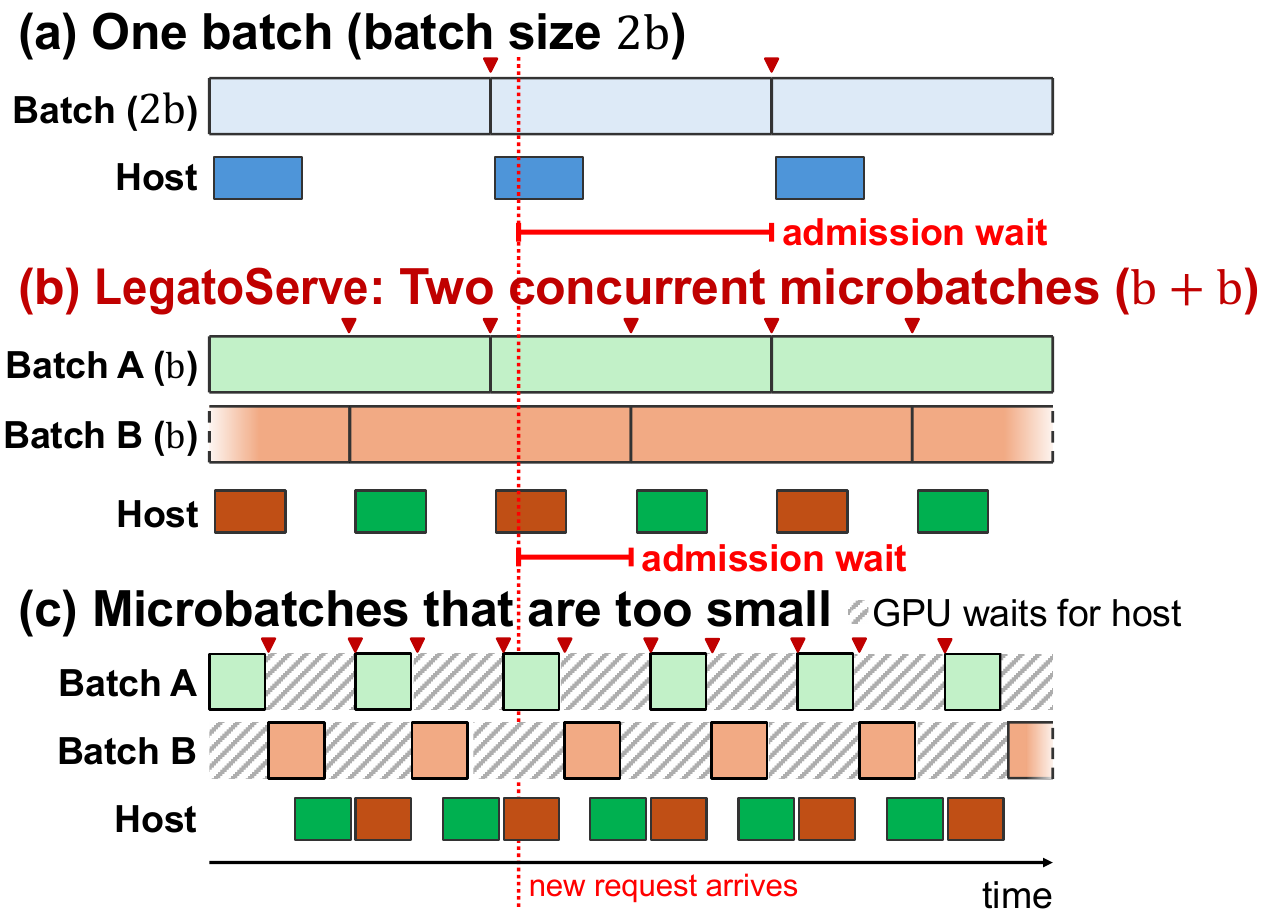}}
        \vspace{-2.0ex}
        \caption{Microbatch execution.}
        \label{fig:micro-batch}
    \end{minipage}
    \hfill
    \begin{minipage}[t]{0.365\textwidth}
        \centering
        \parbox[c][1.68in][c]{\linewidth}{\centering
            \includegraphics[width=\linewidth,height=1.66in,keepaspectratio]{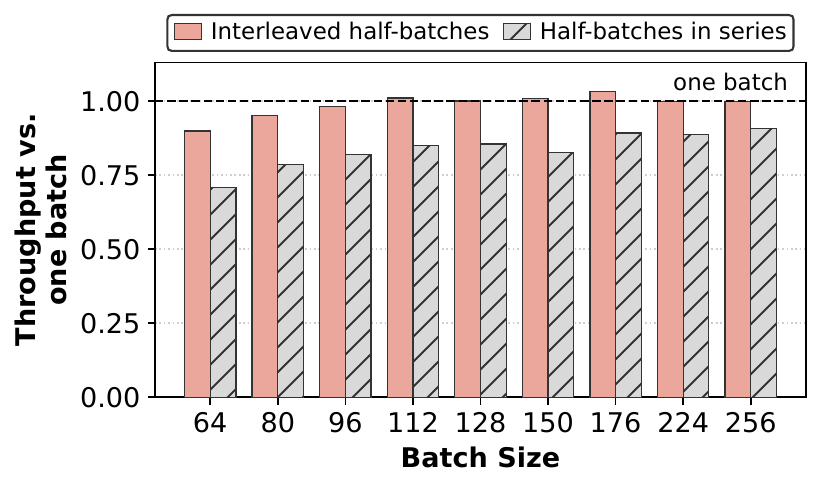}}
        \vspace{-2.0ex}
        \caption{Relative throughput.}
        \label{fig:interleave-micro}
    \end{minipage}
    \hfill
    \begin{minipage}[t]{0.325\textwidth}
        \centering
        \parbox[c][1.68in][c]{\linewidth}{\centering
            \includegraphics[width=\linewidth,height=1.66in,keepaspectratio]{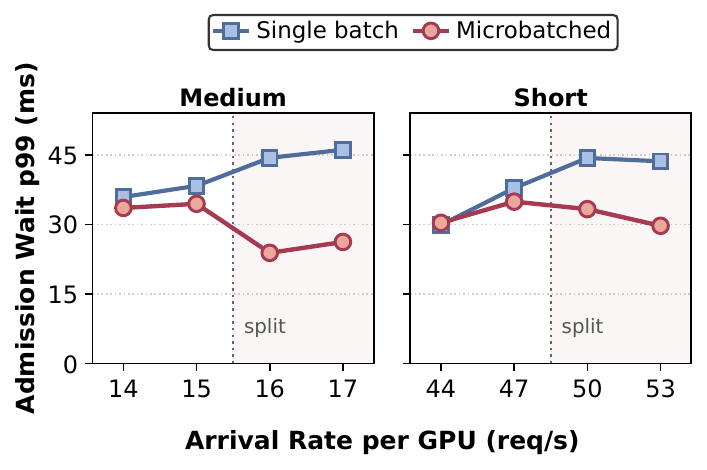}}
        \vspace{-2.0ex}
        \caption{Admission latency.}
        \label{fig:microbatch-admission}
    \end{minipage}
    \vspace{-0.5ex}
\end{figure*}

\noindent\textbf{Continuation router.}
Each continuation worker decodes the requests it receives until they finish, so its load is the number of frames those requests have yet to generate.
Request lengths vary widely, and balancing request counts can leave one worker with far more frames than another.
LLM serving systems predict output lengths to allocate memory~\cite{jin2023s3}, schedule requests~\cite{zheng2023response,qiu2024ssjf,fu2024ltr,shahout2025trail}, and balance load across instances~\cite{jain2024router,wang2026star}, but because a response's length is hard to infer from its prompt, they rank requests instead~\cite{fu2024ltr} or re-predict from hidden states during decoding~\cite{shahout2025trail,wang2026star}.
TTS output length, in contrast, is largely set by the target text and the speaking rate. Flow-matching TTS models such as F5-TTS already estimate duration from the ratio of target to reference character counts~\cite{chen2025f5}, whereas autoregressive TTS duration also varies with language, punctuation pauses, and each model's speaking rate.

\sys therefore fits an offline linear predictor per model and language using target character counts and punctuation to predict output length in frames. Evaluating it on 384 held-out requests per configuration across S2-Pro and Qwen3-TTS in English and Chinese yields a duration-weighted p90 relative error of 10.0\% to 18.2\%. Naive text-token counts yield higher Chinese error, and transferring S2-Pro coefficients to Qwen3-TTS by scaling frame rate alone inflates Chinese error to 32.6\%, showing that each model needs its own fit. In an eight-worker dispatch simulation measuring max-to-mean frame load without queueing, length-aware routing lowers imbalance from 1.45--1.47 under least-requests to 1.13--1.14, within 0.01 of a true-length greedy oracle (Fig.~\ref{fig:route-imbalance}). Online calibration changes imbalance by at most 0.0014, so \sys uses the static predictor.

\subsection{Continuation Scheduling}
\label{sec:design:continuation-sched}
\label{sec:design:microbatch}

Within each continuation GPU, the scheduler prioritizes urgent requests, such as newly migrated requests with minimal playback slack or paused requests running low on slack, while keeping active per-step batches below the step-time limit without evicting resident KV caches.

\noindent\textbf{Playback-slack scheduling.}
Running every resident request in each decode step can push step latency past the pacing limit. Frontend admission caps per-worker residency within GPU KV capacity so active streams are never evicted, while \sys temporarily pauses excess resident requests to bound step latency. To choose which requests to run, \sys computes each request's playback slack as its buffered audio duration minus elapsed playback time, remaining decode time for the current chunk, and a safety margin. It runs requests with the least slack first. The running set is reconsidered at window boundaries, when a request finishes, or when a paused request runs low on playback slack. A newly migrated request joins at the next step and, if the running set is full, replaces the request with the most slack. It queues only if the GPU has insufficient KV-cache space.

\noindent\textbf{Microbatched continuation decoding.}
Because requests join only between decode steps, a single large batch can delay an arriving request by up to a full step (Fig.~\ref{fig:micro-batch}a).
\sys splits large batches into two concurrent microbatches on separate GPU lanes offset by half a step, overlapping one lane's host preparation with the other's GPU execution so a step starts every half step (Fig.~\ref{fig:micro-batch}b).
Splitting a small batch, however, makes half a step shorter than host preparation and leaves the GPU idle (Fig.~\ref{fig:micro-batch}c).
\sys therefore enables two-lane microbatching only above a residency threshold (splitting at 80 resident requests and merging at 64 in our H20 deployment) and assigns each arrival to the lighter lane. On one H20 for S2-Pro, concurrent microbatches retain 90--103\% of single-batch throughput across batch sizes 64--256, versus 71--91\% sequentially (Fig.~\ref{fig:interleave-micro}), cut p99 admission wait from 44--46\,ms to 24--33\,ms above the split threshold (Fig.~\ref{fig:microbatch-admission}), and lower p99 wait by 4.5--21.3\,ms with 99.7--100\% stall-free playback under per-lane slack selection.
Microbatching splits work within C to halve admission wait without a 200\,ms TTFA deadline, rather than replacing I--C GPU isolation where a compute-saturated C lane slows colocated I steps (Sec.~\ref{sec:bg:latency}). Microbatching is useful when the first-chunk playback runway is short or continuation batches are large, reducing the time newly migrated requests wait to join a decode step.

\subsection{Streaming Audio Detokenization and Placement}
\label{sec:design:detokenizer}

As described in Sec.~\ref{sec:bg:model}, the audio detokenizer converts generated frames into playable PCM audio chunks and streams them to the client.
Designing this stage efficiently requires avoiding redundant recomputation across chunks, recovering from stalled or failing workers, preventing large continuation detokenization batches from delaying first-window synthesis, and placing detokenizers on dedicated GPUs or in-process with AR according to vocoder cost.

\begin{figure}[t]
    \centering
    \begin{subfigure}[t]{0.48\columnwidth}
        \centering
        \includegraphics[width=\linewidth]{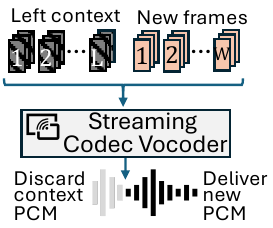}
        \vspace{-2.5ex}
        \caption{Window-based.}
        \label{fig:vocoder-window}
    \end{subfigure}
    \hfill
    \begin{subfigure}[t]{0.48\columnwidth}
        \centering
        \includegraphics[width=\linewidth]{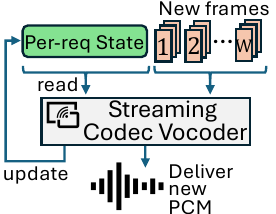}
        \vspace{-2.5ex}
        \caption{State-reuse.}
        \label{fig:vocoder-state-reuse}
    \end{subfigure}
    \vspace{-0.5ex}
    \caption{Streaming audio detokenization strategies.}
    \label{fig:detokenization}\vspace{-1.5ex}
\end{figure}

\begin{figure*}[t]
    \centering
    \begin{minipage}[t]{0.39\textwidth}
        \centering
        \includegraphics[width=\linewidth]{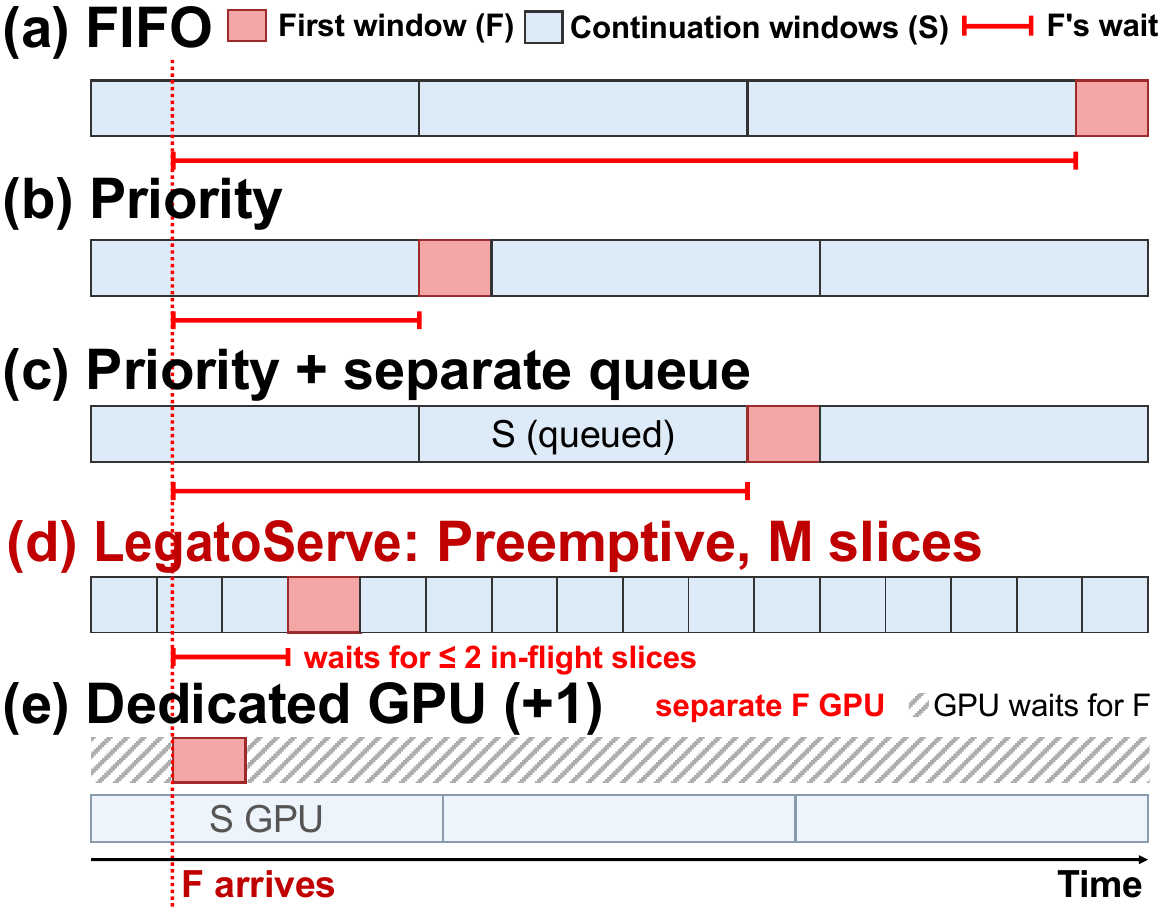}
        \vspace{-4.0ex}
        \caption{Vocoder scheduling.}
        \label{fig:vocoder-priority}
    \end{minipage}
    \hfill
    \begin{minipage}[t]{0.59\textwidth}
        \centering
        \includegraphics[width=\linewidth]{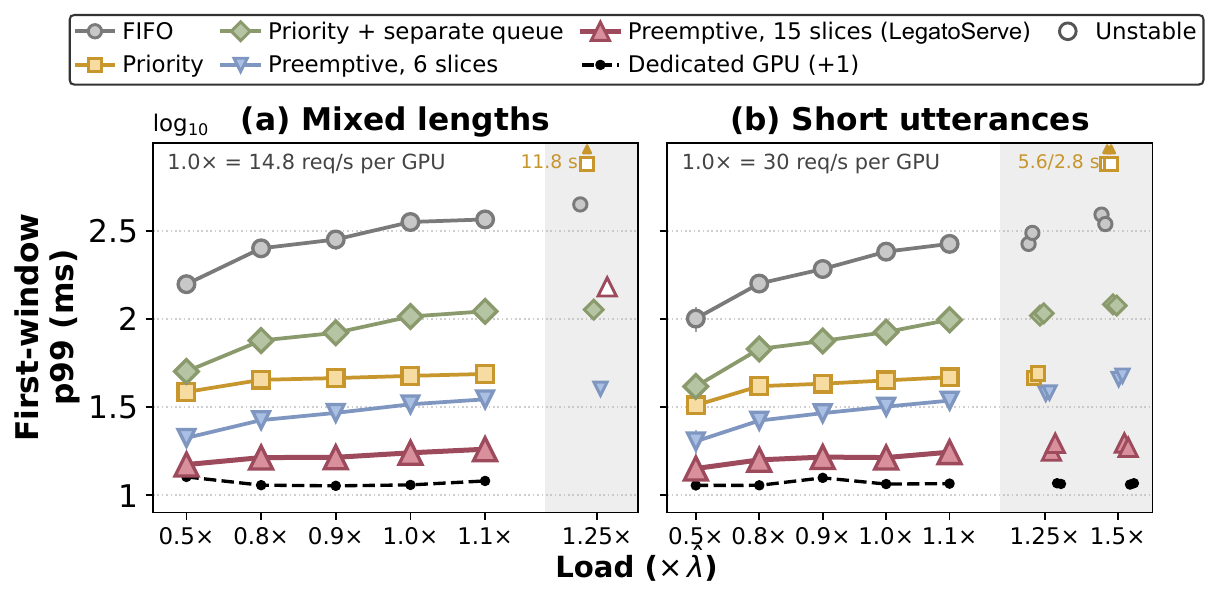}
        \vspace{-4.0ex}
        \caption{S2-Pro first-window vocoder latency.}
        \label{fig:vocoder-fs-sched}
    \end{minipage}
    \vspace{-0.5ex}
\end{figure*}

\noindent\textbf{Window-based and state-reuse decoding.}
Streaming detokenizers preserve continuity across chunks in two ways (Fig.~\ref{fig:detokenization}).
In \emph{window-based decoding} (Fig.~\ref{fig:vocoder-window}), each chunk is decoded with a bounded left-context window, recomputing activations over the overlap and discarding the overlapping PCM samples.
Because every invocation carries its own context, chunks can run statelessly on any worker without migrating state, at the cost of redundant computation.
In \emph{state-reuse decoding} (Fig.~\ref{fig:vocoder-state-reuse}), the worker persists per-request attention KV caches, convolutional buffers, and overlap-add history across chunks, processing only new frames.
State reuse eliminates redundant work but pins a request to the worker holding its state, so moving a request requires state migration or falling back to window-based decoding.
\sys supports both modes: it runs state-reuse decoding by default for throughput and falls back to stateless window-based decoding to reroute chunks off overloaded or failed workers.

\noindent\textbf{Preemptive first-window scheduling.}
Regardless of execution mode, a vocoder worker serves both first windows and large continuation batches on the same GPU.
As Fig.~\ref{fig:vocoder-priority} shows, host-side first-in, first-out (FIFO) or priority queues cannot preempt an unsplit continuation batch already executing or queued on the shared device-side CUDA stream, even with a separate submission lane.
\sys instead splits each continuation-batch forward pass along its layer boundaries into $M$ sequential slices and launches them incrementally onto the CUDA stream.
To avoid GPU idle gaps without building a deep stream queue, the worker keeps at most two slices in flight on the stream, one executing and one queued, checking for waiting first-window requests before launching each next slice.
Whenever a first-window batch arrives, it runs ahead of the remaining continuation slices, bounding its stream wait to at most two slices. Fig.~\ref{fig:vocoder-fs-sched} evaluates this mechanism for S2-Pro on one H20, where shaded regions mark stress loads and hollow markers denote unstable runs below 98\% offered-window delivery.
At the planned mixed-length load of 14.8 requests/s, or 65\% of standalone continuation capacity, 15-slice preemption, our default for S2-Pro cluster runs, cuts first-window p99 latency from 47\,ms under single-queue priority to 17\,ms, including 7\,ms of stream wait, approaching the 11\,ms p99 of a dedicated first-window GPU.
Finer slicing trades latency against host launch overhead.
On mixed lengths, 15-slice preemption stays stable through $1.1\times$ load at 72\% capacity, whereas at $1.25\times$ load and 81\% capacity the host scheduler saturates and requires coarser 6-slice preemption or an extra GPU.
On short utterances at 30 requests/s, both 6- and 15-slice preemption remain stable through $1.5\times$ load, while unsplit priority destabilizes under backlog scanning.

\noindent\textbf{Pool placement and stateless failover.}
\sys colocates the detokenizer with AR workers only when sharing saves whole GPUs without breaking AR latency budgets (Sec.~\ref{sec:pic:topology}), using dedicated detokenizer pools for heavy vocoders like S2-Pro and Drama~3, and in-process colocation for lightweight ones like Qwen3-TTS.
Within a dedicated detokenizer pool, each stream routes to an assigned stateful worker with $M$-slice preemption. Because both vocoders are causal, stateful caching matches full-context decoding up to floating-point rounding (Sec.~\ref{sec:Implementation}), while failover replays a bounded left-context window with overlap-add crossfading (512 samples on S2-Pro) to smooth boundary transitions without migrating state.

\subsection{Workload-Aware Capacity Planning}
\label{sec:pic:topology}

The GPU share needed by each stage varies with the model, utterance length, prefix-cache hit rate, and hardware.
\sys uses a profile-driven planner to choose between monolithic and disaggregated P--I--C deployment and, when disaggregating, to select the GPU counts $(N_P, N_I, N_C, N_D)$, per-stage batch limits, and dedicated versus in-process detokenizer placement.
Let $\mu_P$ be the profiled prefill throughput in requests/s per GPU, and let $\mu_I, \mu_C, \mu_D$ be the profiled per-GPU frame throughputs at each downstream stage's batch limit, where a request requires on average $n_I \le H-1$ initial-decode frames, fewer only when utterances end before frame~$H$, $n_C$ continuation frames, and $n_D$ total detokenized frames.
When detokenization runs on dedicated GPUs ($N_D > 0$), the sustainable request rate $\lambda$ is bounded by the bottleneck pool:
\begin{equation}
\lambda \;\le\;
\min\!\left\{N_P\mu_P,\;\frac{N_I\mu_I}{n_I},\;\frac{N_C\mu_C}{n_C},\;\frac{N_D\mu_D}{n_D}\right\} .
\label{eq:pic:pool-capacity}
\end{equation}
For a given GPU budget, the planner enumerates integer splits together with discrete per-stage batch-limit candidates in milliseconds and discards splits where P and I workers cannot be paired within nodes over NVLink.
Because I-to-C transfers overlap with playback, C workers can sit on remote nodes over remote direct memory access (RDMA).
Because each stage's throughput $\mu_s$ is profiled offline at its SLO-compliant operating point, Eq.~\ref{eq:pic:pool-capacity} provides a fast steady-state capacity estimate without modeling full end-to-end tail distributions. Following LLM serving systems that support both disaggregated and colocated execution~\cite{patel2024splitwise,dynamo2025}, the planner compares predicted P--I--C goodput against profiled monolithic capacity for the target model, utterance-length mix, and GPU budget, selecting P--I--C when it exceeds monolithic capacity beyond a small safety margin.

\noindent\textbf{Colocation rule.}
The planner also decides whether detokenization $D$ needs dedicated GPUs or can run in-process on AR workers.
Let $\lambda_C = \mu_C / n_C$ and $\lambda_D = \mu_D / n_D$ be their standalone per-GPU request rates, and let $r_{\mathrm{AR}}$ be the profiled AR throughput retention under in-process colocation.
Under this C--D capacity model, running $D$ in-process is beneficial when
\begin{equation}
r_{\mathrm{AR}} > r^{*} \triangleq \frac{\lambda_D}{\lambda_C + \lambda_D} .
\label{eq:pic:colocate-d}
\end{equation}
The planner also requires the profiled p99 detokenization latency under colocation to remain below the stricter of the first-window TTFA headroom and continuation-window playback budget.
When both checks pass, it sets $N_D = 0$, drops the $N_D$ term from Eq.~\ref{eq:pic:pool-capacity}, and substitutes profiled colocated AR throughputs, otherwise provisioning a dedicated detokenizer pool.
In our profiles, S2-Pro favors dedicated detokenizer GPUs, whereas Qwen3-TTS favors in-process colocation.

\noindent\textbf{Static planning versus elastic switching.}
Although P, I, and C share AR weights, active utterances on C can occupy a worker for 5--45\,s at p99 across short, medium, and mixed workloads, compared with about a second or less on P and I, and detokenizer GPUs hold separate weights.
Arrival-rate changes under a fixed length mix scale all pools together, and across modeled shifts between short, medium, and mixed workloads on 24 GPUs with fixed detokenizer capacity, per-phase P--I--C reassignment raises sustainable capacity by 4.3\% over the best static split.
\sys therefore avoids fine-grained role switching for short-term workload fluctuations and re-plans pool splits at coarse intervals when the workload mix shifts, bringing up new C workers before draining old ones.

\section{Implementation}
\label{sec:Implementation}

\noindent\textbf{Disaggregated runtime and state transfer.}
We build \sys on SGLang-Omni~\cite{sglangomni2026} and Ray Core~\cite{moritz2018ray} to manage planner-sized P, I, C, and detokenizer pools (Sec.~\ref{sec:pic:topology}), with CPU frontends handling tokenization, prompt assembly, and PCM streaming.
Cross-stage handoffs transfer the Temporal AR KV cache, last frame, and metadata via intra-node CUDA peer copies (P-to-I) or Mooncake RDMA~\cite{qin2026mooncake} (I-to-C), with asynchronous KV injection on C workers to avoid stalling decode.

\noindent\textbf{AR engine.}
All evaluated SGLang-Omni systems use the same AR engine and single-GPU optimizations, including CUDA graphs for the nested AR loops, optimized attention and sampling kernels, prefix caching, and post-warmup Python GC freezing.
The engine overlaps host scheduling with GPU execution.
On continuation workers, it decouples KV-cache residency from the active batch to support playback-slack scheduling and interleaved microbatching.

\noindent\textbf{Reference encoding and audio detokenization.}
Reference clips are encoded once and cached.
S2-Pro encodes references on CPUs (1.16\,s for a 10\,s clip on 16 Xeon 8457C threads), whereas Qwen3-TTS runs CUDA-graphed reference and speaker encoders in-process on prefill-capable GPUs before uncached prefill (7.1\,ms median, 7.4\,ms p99 for 10\,s on one H20), avoiding a separate encoder pool.
The S2-Pro vocoder runs in FP16 because BF16 introduces audible artifacts, matching the full-context FP32 reference at 56.2--57.0\,dB SNR (max error below 0.002) on a 1,145-frame parity check.
Rewriting its dilated convolutions with dilations 3 and 9 over interleaved phases for tensor cores, together with 32-bit indexing in compiled activations, cuts per-frame continuation GPU time by 1.9$\times$, from 0.29 to 0.15\,ms/frame.
Stateful vocoder workers persist per-request state across chunks and submit continuation batches in $M$ slices for first-window preemption.
If a worker crashes, stalls, or misses its decode bound, the frontend reroutes later chunks to a healthy worker via stateless window-based decoding.

\noindent\textbf{AI Usage Disclosure.}
Parts of \sys were developed with the assistance of Claude Code and OpenAI Codex.

\section{Evaluation}
\label{sec:eval}

\begin{figure*}[t]
    \centering
    \begin{minipage}[b]{\textwidth}
        \centering
        \includegraphics[width=\linewidth]{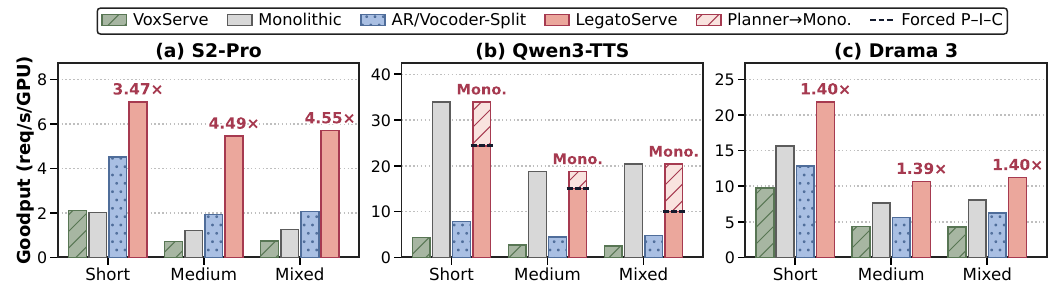}
        \vspace{-2.8ex}
        \caption{End-to-end goodput. S2-Pro and Qwen3-TTS run on 24 H20s, Drama~3 on 8.}
        \label{fig:e2e-goodput}
    \end{minipage}
    \vspace{-1.0ex}
\end{figure*}

\begin{figure*}[t]
    \centering
    \begin{minipage}[b]{0.440\textwidth}
        \centering
        \includegraphics[width=\linewidth,trim=10.0bp 0.8bp 3.5bp 4.5bp,clip]{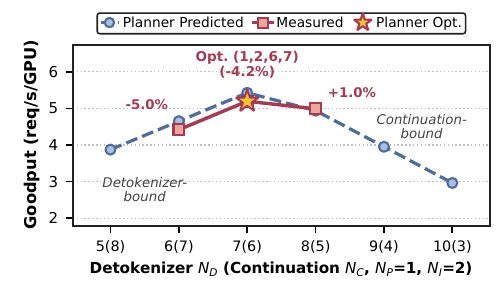}
        \vspace{-2.8ex}
        \caption{Planner validation (16 H20s).}
        \label{fig:planner-val}
    \end{minipage}%
    \hfill%
    \begin{minipage}[b]{0.440\textwidth}
        \centering
        \includegraphics[width=\linewidth,trim=13.5bp 9.0bp 2.5bp 6.0bp,clip]{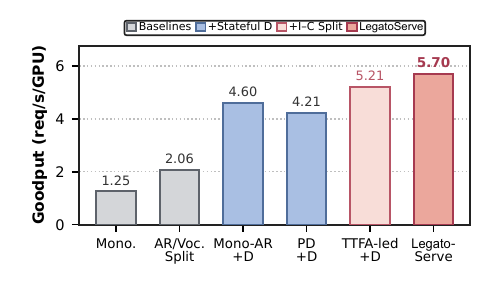}
        \vspace{-2.8ex}
        \caption{S2-Pro mixed ablation.}
        \label{fig:ablation}
    \end{minipage}
    \vspace{-1.0ex}
\end{figure*}

\begin{figure*}[t]
    \centering
    \begin{minipage}[b]{0.440\textwidth}
        \centering
        \includegraphics[width=\linewidth]{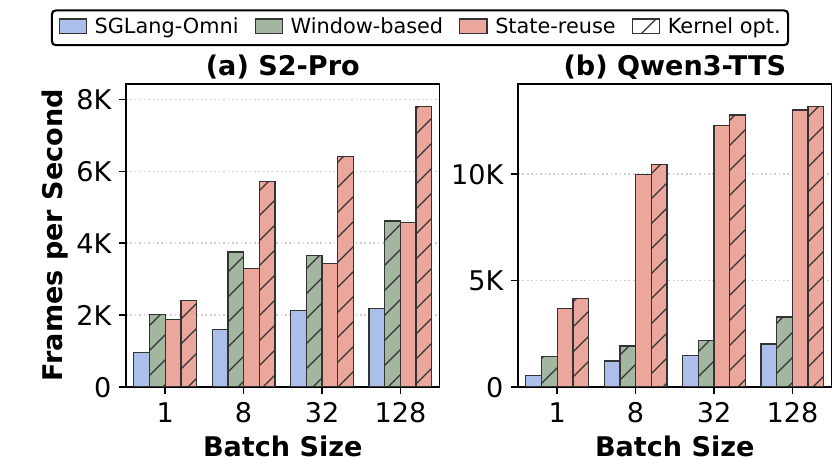}
        \vspace{-2.8ex}
        \caption{Vocoder throughput by batch size on one H20.}
        \label{fig:vocoder-variants}
    \end{minipage}%
    \hfill%
    \begin{minipage}[b]{0.540\textwidth}
        \centering
        \includegraphics[width=\linewidth]{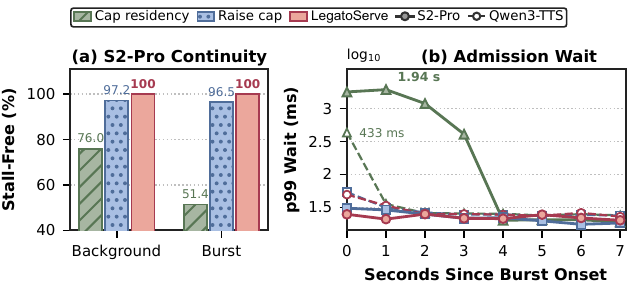}
        \vspace{-2.8ex}
        \caption{Playback-slack scheduling under bursts on one H20.}
        \label{fig:slack-bursts}
    \end{minipage}
    \vspace{-1.0ex}
\end{figure*}

\begin{figure*}[t]
    \centering
    \begin{minipage}[b]{0.323\textwidth}
        \centering
        \includegraphics[width=\linewidth,trim=13.5bp 2.0bp 8.5bp 5.5bp,clip]{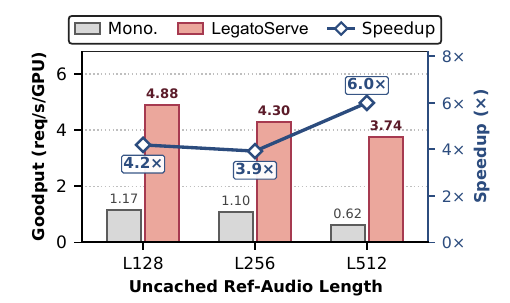}
        \vspace{-2.8ex}
        \caption{S2-Pro cold-reference goodput.}
        \label{fig:coldref}
    \end{minipage}%
    \hfill%
    \begin{minipage}[b]{0.375\textwidth}
        \centering
        \raisebox{8pt}{\includegraphics[width=\linewidth,trim=2.0bp 8.5bp 1.5bp 5.5bp,clip]{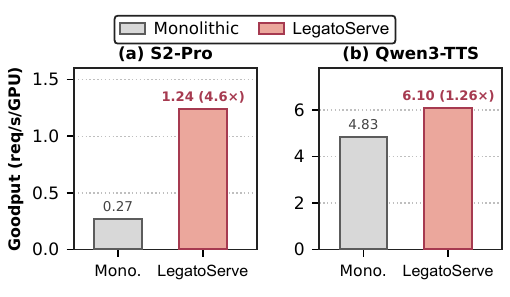}}
        \vspace{-2.8ex}
        \caption{Extended-long goodput.}
        \label{fig:extlong}
    \end{minipage}%
    \hfill%
    \begin{minipage}[b]{0.282\textwidth}
        \centering
        \includegraphics[width=\linewidth,trim=4.0bp 3.8bp 4.0bp 3.5bp,clip]{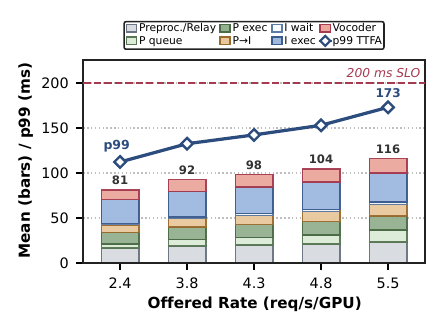}
        \vspace{-2.8ex}
        \caption{S2-Pro TTFA breakdown.}
        \label{fig:ttfa-kv}
    \end{minipage}
    \vspace{-1.0ex}
\end{figure*}

We evaluate our \sys prototype on NVIDIA H20 clusters, covering methodology (Sec.~\ref{sec:eval:setup}), end-to-end goodput (Sec.~\ref{sec:eval:e2e}), ablations and component studies (Sec.~\ref{sec:eval:components}), and sensitivity to bursts, cold prefixes, long utterances, and tighter TTFA targets (Sec.~\ref{sec:eval:sensitivity}).

\subsection{Methodology}
\label{sec:eval:setup}

\noindent\textbf{Testbed and models.}
We evaluate BF16 S2-Pro, 1.7B Qwen3-TTS, and BF16 Drama~3~\cite{drama3}, a 35B mixture-of-experts model, on three eight-GPU NVIDIA H20 (96\,GB) nodes with intra-node NVLink and four 400\,Gbps RDMA Ethernet ports per node.
We evaluate all three models on end-to-end goodput (Drama~3 on one node), S2-Pro and Qwen3-TTS on core component studies, and use S2-Pro for deep ablations and sensitivity studies across four pools.

\begin{table}[t]
    \centering
    \caption{Evaluation workloads and measured mean audio durations.}
    \label{tab:workloads}
    \vspace{-0.5ex}
    \footnotesize
    \setlength{\tabcolsep}{2pt}
    \begin{tabular*}{\columnwidth}{@{\extracolsep{\fill}}lcccc@{}}
        \hline
        & \multicolumn{3}{c}{\textbf{Mean audio duration (s)}} & \\
        \textbf{Workload} & \textbf{S2-Pro} & \textbf{Qwen3-TTS} & \textbf{Drama~3} & \textbf{Prefix} \\
        \hline
        Short              & 6.0  & 5.8  & 6.8  & Warm \\
        Medium             & 14.6 & 13.1 & 16.8 & Warm \\
        Mixed (60/30/10\%) & 13.1 & 11.9 & 15.3 & Warm \\
        Ext-Long           & 61.0 & 50.9 & --   & Warm \\
        Cold-Ref           & 14.6 & --   & --   & 128--512 frames \\
        \hline
    \end{tabular*}
    \vspace{-1.5ex}
\end{table}

\noindent\textbf{Workloads and datasets.}
Open-loop Poisson requests replay deterministic English--Chinese traces from CV3-Eval~\cite{du2025cosyvoice3}, LibriTTS~\cite{zen2019libritts}, and AISHELL-3~\cite{shi2021aishell3} (Table~\ref{tab:workloads}), using one warmed reference voice per language in main runs and uncached prefixes or long-tail passages in Sec.~\ref{sec:eval:sensitivity}.

\noindent\textbf{Baselines.}
To the best of our knowledge, no existing streaming TTS serving system supports multi-stage AR disaggregation across a GPU cluster.
We compare \sys, using the planner-selected $(2,2,8,12)$ split for S2-Pro on 24 H20 GPUs, against three baselines scaled across the same 24 GPUs.
On S2-Pro and Qwen3-TTS, all SGLang-Omni systems share the same chunking schedule per model, using $F=4$ first-window frames ramping to $W=64$ on S2-Pro and $F=4$ ramping to $W=8$ on Qwen3-TTS.
On Drama~3, every system runs on one eight-GPU node and starts with $F=3$; windows ramp to $W=64$ in monolithic and AR/vocoder-split serving but to $W=32$ in \sys, which uses a $(1,1,3,3)$ split on medium and mixed and $(1,2,2,3)$ on short traffic.
\begin{itemize}
\item \textbf{Monolithic.} Replicates our optimized SGLang-Omni AR engine and vocoder (Sec.~\ref{sec:Implementation}) independently on each GPU with no cross-GPU state sharing.
\item \textbf{AR/vocoder-split.} Represents component-level disaggregation, the design adopted by vLLM-Omni and SGLang-Omni~\cite{yin2026vllmomni,sglangomni2026}, on the same AR engine, sizing AR and detokenizer pools with our capacity model while using SGLang-Omni's native stateless window-based vocoder and FIFO queue (Fig.~\ref{fig:ablation} isolates our stateful detokenizer).
\item \textbf{VoxServe~\cite{kamahori2026voxserve}.} Replicates open-source VoxServe on Qwen3-TTS across GPUs. Because S2-Pro is unsupported out of the box, ported VoxServe implements its deadline-aware async scheduler and stateful vocoder on our optimized S2-Pro engine, sharing our AR and vocoder kernels while omitting SM partitioning, which Fig.~\ref{fig:colocate-interference} shows degrades AR decode, and vocoder CUDA graphs. We port it to Drama~3 in the same way, but with vocoder CUDA graphs and the better of 17- and 64-frame window limits on each workload.
\end{itemize}

\noindent\textbf{Metric and protocol.}
We report SLO-gated goodput per GPU: the highest offered rate per GPU on our search grid at which at least 99\% of requests meet both a 200\,ms server-side TTFA target and stall-free playback.
Playback starts upon the first audio byte without prebuffering, and a request fails continuity if cumulative stall reaches 10\,ms.
We bracket capacity cliffs with adaptive 5--10\% rate sweeps near saturation over 120\,s open-loop Poisson windows, extended to 180\,s for long utterances, draining in-flight requests, counting unfinished ones as failures, and marking passing top rates as lower bounds.

\subsection{End-to-End Serving Performance}
\label{sec:eval:e2e}

\noindent\textbf{S2-Pro end-to-end goodput.}
Fig.~\ref{fig:e2e-goodput}a compares SLO-gated per-GPU goodput across all four systems on 24 H20 GPUs.
\sys sustains 7.00, 5.46, and 5.70\,requests/s per GPU across short, medium, and mixed workloads, achieving 3.47--4.55$\times$ the goodput of monolithic serving, 1.55--2.84$\times$ that of AR/vocoder-split serving, and 3.33--7.70$\times$ that of ported VoxServe.
On short utterances, offloading S2-Pro's heavy vocoder in AR/vocoder-split reaches 2.24$\times$ monolithic goodput, and combining our stateful sliced detokenizer with P--I--C isolation adds another 1.55$\times$ (separated on mixed traffic in Fig.~\ref{fig:ablation}).
On medium and mixed utterances, continuation decoding dominates GPU residency: keeping initial and continuation decode together forces AR/vocoder-split to cap decode batch size to protect the 200\,ms TTFA SLO, while ported VoxServe drops from 2.10 to 0.72--0.74\,requests/s per GPU as longer decode runs contend with the heavy vocoder.
By decoupling continuation decode from the TTFA path, \sys maintains large continuation batches without violating TTFA, widening its gain to 2.77--2.84$\times$ over AR/vocoder-split and 4.49--4.55$\times$ over monolithic serving.

\noindent\textbf{Qwen3-TTS end-to-end goodput.}
Qwen3-TTS reverses the ordering between monolithic and AR/vocoder-split serving (Fig.~\ref{fig:e2e-goodput}b).
Because Qwen3-TTS uses a lightweight 12.5\,Hz vocoder, dedicating whole GPUs to detokenization underutilizes the vocoder pool and starves AR capacity, confirming our colocation rule in Sec.~\ref{sec:pic:topology}.
On short, medium, and mixed workloads, our planner selects monolithic serving with in-process detokenization, reusing the same measured deployment as the monolithic baseline, and sustains 33.99, 18.78, and 20.42\,requests/s per GPU, compared with 7.82, 4.44, and 4.74 for AR/vocoder-split and 2.55--4.34 for VoxServe, which hits the 200\,ms TTFA limit at 187.5--199.3\,ms p99 TTFA while remaining 100\% stall-free. By contrast, forcing P--I--C disaggregation with in-process detokenization sustains 24.37, 15.04, and 10.00\,requests/s per GPU (0.72$\times$, 0.80$\times$, and 0.49$\times$ monolithic, with 99.94--100\% stall-free playback and 159.0--189.6\,ms p99 TTFA at those rates), as Qwen3-TTS's shorter decode steps leave more TTFA headroom for sharing the GPU while dedicated pools limit cross-stage sharing. On extended-long passages, the planner selects P--I--C for a 1.26$\times$ gain over monolithic serving (Sec.~\ref{sec:eval:sensitivity}).

\noindent\textbf{Drama~3 end-to-end goodput.}
We measure Drama~3, a 35B mixture-of-experts model, on one eight-GPU server (Fig.~\ref{fig:e2e-goodput}c).
The P, I, and C stages of a request share a server, so one server already holds a whole deployment, and more servers add copies of it.
An I worker hands a request to C after 64 frames rather than after the first window, so that C starts with more audio in hand and has fewer frames left to generate.
On short, medium, and mixed workloads, \sys sustains 21.85, 10.69, and 11.22\,requests/s per GPU, 1.39--1.40$\times$ the goodput of monolithic serving, 1.70--1.91$\times$ that of AR/vocoder-split, and 2.25--2.61$\times$ that of ported VoxServe.
At its medium limit, \sys keeps about 381 requests open per continuation GPU, whereas a monolithic GPU meets the TTFA and playback targets with at most about 66.
AR/vocoder-split falls below monolithic serving because its stateless window-based vocoder needs four of every eight GPUs.

\subsection{Component Benchmarks and Capacity Planning}
\label{sec:eval:components}

\noindent\textbf{Disaggregation ablation.}
Fig.~\ref{fig:ablation} compares six placements on 24 H20 GPUs under S2-Pro mixed traffic, with each architecture using its selected pool split and relative gains computed from unrounded cluster rates.
Mono-AR+D, which uses a stateful sliced detokenizer, achieves 4.60\,requests/s per GPU, compared with 2.06 for AR/vocoder-split with stateless detokenization.
The two configurations use 11 AR and 13 D GPUs, and 12 AR and 12 D GPUs, respectively, so the difference reflects both detokenizer design and pool sizing.

We then compare AR placements under the same 12-GPU stateful detokenizer pool.
PD+D assigns 2 GPUs to prefill and 10 to a shared initial and continuation decode pool, reaching 4.21\,requests/s per GPU. It trails Mono-AR+D because dedicating 2 GPUs to prefill leaves fewer GPUs for decode while initial and continuation decode remain coupled under the 200\,ms TTFA SLO, preventing the shared decode pool from scaling batch size.
Separating continuation decode in our two-stage TTFA-led+D variant (4 shared P+I, 8 C, and 12 D GPUs, with the same engine, routing, and chunk schedule as \sys) raises goodput to 5.21\,requests/s per GPU, 23.5\% above PD+D.
Splitting those 4 GPUs into 2 P and 2 I in \sys reaches 5.70\,requests/s per GPU, 9.5\% above TTFA-led+D and 35.3\% above PD+D. At that load, TTFA-led+D hits 211.0\,ms p99 TTFA (98.38\% attainment), versus 172\,ms (99.83\%) for \sys.

\noindent\textbf{Capacity planner validation.}
We first evaluate pool sizing on 16 H20 GPUs with S2-Pro medium traffic (Fig.~\ref{fig:planner-val}).
Fixing $N_P=1$ and $N_I=2$, we compare three adjacent C/D splits using single-stage capacities frozen before cluster runs.
The planner selects $(1,2,6,7)$, which achieves the highest measured goodput of the three at 5.20\,requests/s per GPU versus 5.43 predicted.
The adjacent splits $(1,2,7,6)$ and $(1,2,5,8)$ reach 4.42 versus 4.65 predicted and 4.99 versus 4.94 predicted, respectively, matching the planner's ranking and staying within 5.0\% of predicted capacity.

We next evaluate monolithic versus P--I--C selection across four workloads on S2-Pro and Qwen3-TTS (24 H20 GPUs) using frozen single-stage profiles and a 5\% margin. The planner picks P--I--C with dedicated detokenizer GPUs on all four S2-Pro workloads, monolithic in-process detokenization on Qwen3-TTS short, medium, and mixed traffic, and P--I--C with in-process detokenization on extended-long traffic, matching the faster candidate in all eight cases. Prediction error is larger for forced P--I--C on Qwen3-TTS short-to-mixed traffic, where the steady-state model omits cross-stage queueing.

\noindent\textbf{Streaming audio detokenization.}
State reuse and vocoder kernel optimizations both raise detokenizer throughput, but their relative impact depends on the model (Fig.~\ref{fig:vocoder-variants}).
On S2-Pro across batch sizes 1--128, state reuse alone performs within 12\% of our optimized window-based worker, while adding dilated-convolution and indexing optimizations raises throughput to 1.2--1.8$\times$ window-based and 2.5--3.6$\times$ SGLang-Omni.
On Qwen3-TTS, state reuse accounts for nearly all of the gain over window-based decoding, whereas kernel optimizations add at most 12\%, bringing the optimized state-reuse worker to 6.5--8.3$\times$ SGLang-Omni throughput.

\noindent\textbf{Transfer and control-plane overhead.}
On S2-Pro medium traffic across 2.4--5.5\,requests/s per GPU (Fig.~\ref{fig:ttfa-kv}), mean TTFA rises from 80.8 to 116.0\,ms and p99 TTFA stays at 112.2--173.0\,ms under the 200\,ms SLO. Initial decode execution is the largest component at 26.9--32.8\,ms (28--33\%) with minimal I queueing (1.3--2.0\,ms mean, $\le$5.5\,ms p99), while P execution is 12.8--16.0\,ms, P queueing is 4.3--12.9\,ms, P$\to$I handoff and admission is 8.4--13.2\,ms, vocoder is 10.5--15.8\,ms, and preprocessing and relay are 16.7--23.4\,ms. Across all four S2-Pro workloads, end-to-end p99 I$\to$C handoff takes 12.8--28.8\,ms, with cross-host RDMA adding under 0.3\,ms over intra-node NVLink, overlapped with first-window detokenization and under 17\% of its 174\,ms emitted first-window playback (7,680 samples at 44.1\,kHz, after holding back 512 overlap-add crossfade samples from four 2,048-sample frames), leaving most of the runway for continuation decode and detokenization. Near-saturation 24-GPU runs thus sustain 99.94--100\% stall-free playback across all passing operating points on both models, including Qwen3-TTS where cross-host I$\to$C handoff p99 is 46.9--53.4\,ms, under 17\% of its 320\,ms first-window runway, with zero stalls at extended-long saturation.
Across 64,437 requests, admission and routing take 0.12\,ms at p50 and 0.22--0.24\,ms at p99, and total control-plane overhead on the TTFA path is 0.38--0.40\,ms at p50, under 0.4\% of median TTFA.

\subsection{Handling Dynamics and Sensitivity}
\label{sec:eval:sensitivity}

\noindent\textbf{Bursty arrivals.}
On one H20 continuation worker, playback-slack scheduling (\emph{Admit-then-park}, admitting arrivals into KV memory while running at most $S$ requests per step by slack) avoids both continuation admission queueing and step-time overload under periodic 8\,s bursts compared with \emph{Cap residency} and \emph{Raise cap} (Fig.~\ref{fig:slack-bursts}).
Fig.~\ref{fig:slack-bursts}b folds arrivals across all 8\,s burst cycles into 1\,s bins and reports per-bin p99 C-stage admission wait, which governs how quickly migrated requests enter continuation decoding.
On S2-Pro (96-request bursts, $S=112$), \emph{Cap residency} pushes peak p99 wait to 1.94\,s and drops stall-free playback to 76.0\% on background and 51.4\% on burst traffic, while \emph{Raise cap} (256) cuts peak wait to 30.7\,ms but still drops stall-free rates to 97.2\% and 96.5\%. \sys holds peak wait at 25.0\,ms with 100\% stall-free playback.
On Qwen3-TTS (55-request bursts, $S=64$), \emph{Cap residency} similarly pushes peak p99 wait to 418--433\,ms across two runs (run~1 plotted), versus 50--54\,ms for \emph{Raise cap} (88) and 49\,ms for \sys, while Qwen3-TTS's longer 80\,ms frame duration keeps all three policies 100\% stall-free.

\noindent\textbf{Cold references.}
Uncached reference prefixes for pre-registered voices, using pre-encoded codec tokens to isolate AR prefix KV-cache misses from offline audio encoding, degrade monolithic serving far more sharply than \sys because long reference prefill stalls colocated decoding (Fig.~\ref{fig:coldref}).
From L128 to L512 on S2-Pro, monolithic goodput falls from 1.17 to 0.62\,requests/s per GPU.
By isolating reference prefill in the P pool, \sys sustains 4.88, 4.30, and at least 3.74\,requests/s per GPU across L128, L256, and L512, widening its advantage from 4.2$\times$ to at least 6.0$\times$.

\noindent\textbf{Long utterances.}
Longer outputs shift load toward continuation decoding (Fig.~\ref{fig:extlong}).
On S2-Pro extended-long passages averaging 61\,s, \sys sustains 1.24 versus 0.27\,requests/s per GPU for monolithic serving, a 4.6$\times$ gain, and 4.11 versus 0.92, a 4.5$\times$ gain, on a 90\% medium and 10\% long mix.
On Qwen3-TTS extended-long passages averaging 51\,s, \sys with in-process detokenization sustains 6.10 versus 4.83\,requests/s per GPU, a 1.26$\times$ gain.

\noindent\textbf{TTFA target sensitivity.}
Across offered loads on S2-Pro, both baselines and \sys exhibit sharp capacity cliffs where SLO attainment stays near 100\% before dropping abruptly upon saturation.
Sweeping the TTFA SLO target at operating load shows that \sys sustains at least 99\% attainment down to 175\,ms on medium, mixed, and long workloads and 200\,ms on short workloads.

\section{Cost Analysis}
\label{sec:cost}

Goodput per GPU decides how many GPUs a service has to rent.
This section turns the measurements of Sec.~\ref{sec:eval} into money.

\begin{table*}[t]
    \centering
    \caption{GPU rent for one million requests at the highest load that meets the SLO, at \$1.12 per H20 GPU-hour, and the share that \sys saves. Mono.: \sys's planner selects monolithic serving on our optimized engine, as in Fig.~\ref{fig:e2e-goodput}. All baselines except VoxServe on Qwen3-TTS carry our engine optimizations. Drama~3 is measured on 8 GPUs, the other models on 24. --: not measured.}
    \label{tab:cost}
    \vspace{-0.5ex}
    \footnotesize
    \setlength{\tabcolsep}{2pt}
    \begin{tabular*}{\textwidth}{@{\extracolsep{\fill}}llcccccccc@{}}
        \hline
        & & \multicolumn{4}{c}{\textbf{Rent per million requests (\$)}} & \multicolumn{3}{c}{\textbf{Saved by \sys over}} & \textbf{\sys, \$} \\
        \textbf{Model} & \textbf{Workload} & VoxServe & Monolithic & AR/voc.-split & \sys & VoxServe & Monolithic & AR/voc.-split & \textbf{per 1,000\,h audio} \\
        \hline
        \multirow{4}{*}{S2-Pro} & Short & 148 & 154 & 69 & 44 & 70\% & 71\% & 35\% & 26.7 \\
         & Medium & 434 & 255 & 162 & 57 & 87\% & 78\% & 65\% & 14.0 \\
         & Mixed & 337$^{\dagger}$ & 248 & 151 & 55 & 84\% & 78\% & 64\% & 15.0 \\
         & Ext-Long & -- & 1148 & -- & 251 & -- & 78\% & -- & 14.8 \\
        \hline
        \multirow{4}{*}{Qwen3-TTS} & Short & 72 & 9.2 & 40 & 9.2 & 87\% & Mono. & 77\% & 5.7 \\
         & Medium & 117 & 16.6 & 70 & 16.6 & 86\% & Mono. & 76\% & 4.6 \\
         & Mixed & 122 & 15.2 & 66 & 15.2 & 88\% & Mono. & 77\% & 4.6 \\
         & Ext-Long & -- & 64 & -- & 51 & -- & 21\% & -- & 3.6 \\
        \hline
        \multirow{3}{*}{Drama~3} & Short & 32 & 19.9 & 24 & 14.2 & 56\% & 28\% & 41\% & 7.5 \\
         & Medium & 72 & 41 & 56 & 29 & 60\% & 28\% & 48\% & 6.2 \\
         & Mixed & 72 & 39 & 50 & 28 & 62\% & 28\% & 45\% & 6.5 \\
        \hline
    \end{tabular*}

    \vspace{0.5ex}
    \parbox{\textwidth}{\footnotesize $^{\dagger}$From a two-GPU run with 17-frame windows, in which VoxServe sustains at least 0.922\,requests/s per GPU, more than the 0.738 of its 24-GPU run in Fig.~\ref{fig:e2e-goodput} with windows of up to 64 frames.}
    \vspace{-1.5ex}
\end{table*}

\noindent\textbf{Cost model.}
Let $g$ be a system's SLO-gated goodput in requests/s per GPU and $p$ the rent of one GPU for an hour.
Serving one million requests then costs
\begin{equation}
C = \frac{10^6}{3600\,g}\;p ,
\label{eq:cost}
\end{equation}
and compared with a baseline of goodput $g_b$, \sys saves the fraction
\begin{equation}
S = 1 - \frac{C}{C_b} = 1 - \frac{g_b}{g} .
\label{eq:saving}
\end{equation}
The rent cancels out of $S$, so the savings hold for any price that all systems pay alike.
Because $g$ is the load at which 99\% of requests still meet the SLO, each system is charged for the idle capacity that it needs to meet the same latency and playback targets.

\noindent\textbf{Price.}
We take a public quote for the server type of our testbed: an eight-GPU H20 (96\,GB) server for \$6,425 a month on a one-year contract, tax included~\cite{smm2026h20}, which is \$1.12 per GPU-hour.
Other quotes from October and December 2026 lie between \$5,678 and \$7,173~\cite{smm2026h20low,smm2026h20high}, which would move every cost below by at most 12\%.
All quotes are converted to US dollars at the rate of October 12, 2026~\cite{xrates2026}.
Bandwidth to the clients is billed on top and is the same for every system, because all of them send the same audio.

\noindent\textbf{Cost per request.}
Table~\ref{tab:cost} applies Eq.~\ref{eq:cost} to the measured goodput.
On S2-Pro, \sys serves one million short, medium, or mixed requests for \$44--57, compared with \$154--255 for monolithic serving, \$69--162 for AR/vocoder-split, and \$148--434 for VoxServe.
It saves 71--78\% over monolithic serving and 35--65\% over AR/vocoder-split, and 78\% over monolithic serving on extended-long passages.
One thousand hours of generated speech cost \$14--27, compared with \$63--92 for monolithic serving.
On Qwen3-TTS short, medium, and mixed traffic, the planner of \sys selects monolithic serving on our optimized engine, which costs \$9--17, compared with \$40--70 for AR/vocoder-split and \$72--122 for VoxServe.
This is 76--77\% less than AR/vocoder-split and 86--88\% less than VoxServe.
On extended-long passages, where the planner selects P--I--C, \sys saves 21\% over monolithic serving.
On Drama~3, measured on one eight-GPU server, \sys needs \$14--29 per million requests, 28\% less than monolithic serving, 41--48\% less than AR/vocoder-split, and 56--62\% less than VoxServe.

\noindent\textbf{Strong baselines.}
All these savings are over optimized baselines.
Monolithic and AR/vocoder-split serving run on our optimized AR engine (Sec.~\ref{sec:Implementation}), and our ports of VoxServe to S2-Pro and Drama~3 share our AR and vocoder kernels.

\begin{figure}[t]
    \centering
    \includegraphics[width=\columnwidth]{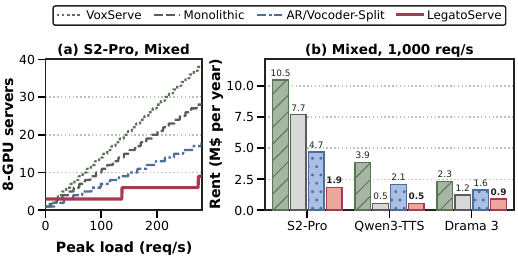}
    \vspace{-2.8ex}
    \caption{Fleet size and yearly rent. P--I--C deployments of \sys grow by 24 GPUs on S2-Pro and by one server on Drama~3; all others grow by one server.}
    \label{fig:cost-fleet}
\end{figure}

\noindent\textbf{Cost of a fleet.}
A service rents whole servers, and \sys adds capacity for S2-Pro in deployments of 24 GPUs, so small services cannot collect the full saving (Fig.~\ref{fig:cost-fleet}a).
On S2-Pro mixed traffic, one deployment serves up to 137\,requests/s.
It needs fewer servers than monolithic serving above 30\,requests/s and fewer than AR/vocoder-split above 49\,requests/s.
At lower loads monolithic serving is as cheap or cheaper, and the planner can keep it.
A Drama~3 deployment of \sys fits in one server, so it never needs more servers than monolithic serving.
At 1,000\,requests/s, monolithic serving needs 100 servers, AR/vocoder-split 61, and \sys 24, which is \$7.7M, \$4.7M, and \$1.9M a year at the monthly rent above (Fig.~\ref{fig:cost-fleet}b).

\noindent\textbf{Where the savings come from.}
The ablation in Fig.~\ref{fig:ablation} separates the two sources on S2-Pro mixed traffic.
Stateful sliced detokenization with a matching pool split lowers the cost of one million requests from \$151 for AR/vocoder-split to \$68.
Separating prefill, initial decode, and continuation decode lowers it further to \$55, another 19\%.
With the same detokenizer pool, P--I--C costs 26\% less than PD disaggregation.

\noindent\textbf{Assumptions.}
The analysis counts the rent of GPU servers only, takes their NVLink and RDMA ports as part of that rent, and sizes every fleet for its peak load.
If a fleet runs at a fraction $u$ of its capacity on average, the cost per request grows by $1/u$ for every system and $S$ stays the same.
Goodput depends on the GPU, so other hardware needs its own measurement of $g$ besides its own price.

\section{Related Work}
\label{sec:related_work}

\noindent\textbf{Disaggregated LLM serving.}
Prefill--decode disaggregation isolates and independently provisions the two phases~\cite{zhong2024distserve,patel2024splitwise,hu2025shuffleinfer,hu2024memserve,jin2024pdserve,deepseekv3,dynamo2025}, and HexGen-2~\cite{jiang2025hexgen2} extends placement across heterogeneous GPUs.
Mooncake~\cite{qin2026mooncake} pools CPU memory and SSDs for KV storage, while Step-3~\cite{step3} and MegaScale-Infer~\cite{zhu2025megascale} split decode steps across attention and feed-forward or expert pools.
Unlike text generation, streaming TTS requires multiple decode frames before first audio, so \sys further separates initial and continuation decode.

\noindent\textbf{Speech and multimodal serving.}
Component-level frameworks separate encoders, AR backbones, and vocoders across GPUs~\cite{singh2025epd,yin2026vllmomni,sglangomni2026,jha2026mstar,chung2026cornserve}, while shared-GPU speech systems coordinate latency via deadline scheduling~\cite{kamahori2026voxserve,zhi2026omnicast}, playback throttling~\cite{zhi2026omnicast}, SM partitioning~\cite{kamahori2026voxserve,zhang2026horizonserve}, and stateful vocoder caching~\cite{kamahori2026voxserve}.
Instead, \sys splits AR decoding in time across planner-sized pools, adapts detokenizer placement per model and workload, and pairs stateful reuse with $M$-slice preemption and stateless fallback (Secs.~\ref{sec:design:detokenizer}--\ref{sec:pic:topology}).

\noindent\textbf{Scheduling prefill and decode on shared GPUs.}
Shared-GPU engines rely on iteration-level batching and paged KV management~\cite{yu2022orca,vllm}, or chunk and overlap compute- and memory-bound phases within a device~\cite{sarathi,nanoflow,kamath2025pod,chen2026muxwise}.
Across nodes, Llumnix~\cite{sun2024llumnix} and PlanetServe~\cite{fang2026planetserve} balance distributed instances, while Andes~\cite{liu2024andes} paces text streaming by quality of experience.
\sys builds on iteration-level batching and paged KV management per worker, adding pool separation to isolate TTFA-critical steps from large-batch continuation.

\section{Discussion and Limitations}
\label{sec:discussion}

\noindent\textbf{Complementary model-side techniques.}
Speculative decoding~\cite{li2025speculative}, multi-token Viterbi decoding~\cite{nguyen2025accelerating}, compressed-to-fine context reduction~\cite{liu2025compressed}, lower-frame-rate codecs like Mimi~\cite{defossez2024moshi}, parallel acoustic-token decoding~\cite{soundstorm}, and weight or KV quantization all reduce single-worker step count or compute and complement \sys after re-profiling.

\noindent\textbf{Model generality and scale.}
Other streaming TTS designs face the same first-audio versus continuation tradeoff, though handoff boundaries vary.
Single-loop AR models with codebook delay patterns or flattened streams~\cite{copet2023simple,gong2026moss} keep multiple frames in flight before the first playable window, semantic-token flow-matching models~\cite{du2024cosyvoice} place the first flow-matching chunk on the TTFA path, and non-autoregressive models~\cite{ren2021fastspeech2,kim2021vits,chen2025f5} fall outside our scope.
Larger backbones and longer-form speech, such as 35B-MoE Fish Audio Drama~3 with PD disaggregation~\cite{drama3}, further favor isolated continuation batching, though larger weights raise replication cost and recurrent or cross-frame codebook state transfers alongside the Temporal AR KV cache.
In our measurements, however, Drama~3 gains less than S2-Pro (Sec.~\ref{sec:eval:e2e}): on one H20, a continuation step takes 24.7\,ms for 192 requests and 40.4\,ms for 384, so doubling the batch raises throughput by only 1.2$\times$.

\noindent\textbf{Limitations and future work.}
Small 1--2 GPU deployments may not amortize whole-GPU splits, and our planner currently compares monolithic against full P--I--C rather than partial splits.
Extending it to partial splits, heterogeneous GPUs, elastic scaling, online role switching, streaming inputs, full-duplex dialogue, and barge-in remains future work.

\section{Conclusion}
\label{sec:conc}

Streaming TTS serving balances a tight first-audio deadline against large-batch continuation throughput and model-dependent detokenization costs.
We presented \sys, which separates prefill, initial decode, and continuation decode across GPU pools with frame-boundary handoffs, adapts detokenizer placement per model and workload, and coordinates execution with profile-driven planning, duration-aware routing, and playback-slack scheduling.
On 24 NVIDIA H20 GPUs, \sys achieves 3.47--4.55$\times$ monolithic and 1.55--2.84$\times$ AR/vocoder-split goodput on short, medium, and mixed S2-Pro workloads, while on Qwen3-TTS our planner selects monolithic in-process detokenization to avoid the over-4$\times$ loss of AR/vocoder-split and activates P--I--C for a 1.26$\times$ gain on extended-long passages. On Drama~3, a 35B mixture-of-experts model, P--I--C on eight GPUs achieves 1.39--1.40$\times$ the goodput of optimized monolithic serving.
\bibliographystyle{plain}

\end{document}